\documentclass[twoside,twocolumn,9pt]{extarticle}
\pdfoutput=1
\usepackage[version=3]{mhchem}
\usepackage[a4paper,left=1.55cm,right=1.55cm,top=1.85cm,bottom=2.0cm]{geometry}
\usepackage{mathptmx}
\usepackage{charter}
\usepackage{helvet}
\usepackage[T1]{fontenc}
\usepackage[utf8]{inputenc}
\usepackage[english]{babel}
\usepackage{graphicx}
\usepackage[format=plain,justification=justified,singlelinecheck=false,font={stretch=1.10,small},labelfont=bf,labelsep=period]{caption}
\usepackage{float}
\usepackage{fancyhdr}
\usepackage{amsmath,amssymb}
\usepackage{siunitx}
\usepackage{booktabs}
\usepackage{multirow}
\usepackage{multicol}
\usepackage{xcolor}
\usepackage[numbers,sort&compress]{natbib}

\usepackage[colorlinks=true,linkcolor=black,citecolor=black,urlcolor=black]{hyperref}

\makeatletter
\renewcommand\section{\@startsection{section}{1}{0pt}{-1.8ex plus -0.5ex minus -0.2ex}{0.8ex plus 0.2ex}{\normalfont\large\bfseries}}
\renewcommand\subsection{\@startsection{subsection}{2}{0pt}{-1.4ex plus -0.4ex minus -0.2ex}{0.5ex plus 0.1ex}{\normalfont\normalsize\bfseries}}
\renewcommand\subsubsection{\@startsection{subsubsection}{3}{0pt}{-1.1ex plus -0.3ex minus -0.1ex}{0.3ex plus 0.1ex}{\normalfont\small\bfseries\itshape}}
\makeatother

\fancypagestyle{firstpage}{\fancyhf{}\fancyfoot[C]{\footnotesize\thepage}}

\begin{document}
\thispagestyle{firstpage}

\twocolumn[{\begin{@twocolumnfalse}
  \vspace*{2pt}
  {\centering\bfseries\LARGE
  Flow-Invariant Programmable Concentration Waveforms via Microfluidic Hydrodynamic Gating for High-Order Molecular Communication\par}
  \vspace{10pt}

  {\centering\large
  Eren Akyol,$^{1,\ast}$ Iman Mokari Bolhassan,$^{1,\ast}$ and Murat Kuscu$^{1,\dagger}$\par}
  \vspace{6pt}

  {\centering\footnotesize\color{black!78}
  $^{1}$Nano/Bio/Physical Information and Communications Laboratory (CALICO Lab) and Center for neXt-generation Communications (CXC),\\
  Department of Electrical and Electronics Engineering, Ko\c{c} University, Rumelifeneri Yolu, 34450 Sar{\i}yer, Istanbul, Turkey\\
  $^{\ast}$These authors contributed equally to this work.\quad $^{\dagger}$Corresponding author: \texttt{mkuscu@ku.edu.tr}\par}
  \vspace{10pt}

  \noindent\rule{\textwidth}{0.5pt}\vspace{5pt}
  {\small\noindent\textbf{Abstract.}\enspace
  Generating programmable chemical waveforms on a chip is essential for probing dynamic biological processes and encoding information in microfluidic molecular communication (MC). However, schemes that toggle inlet valves, pumps, or a single Y-junction branch couple concentration changes to bulk flow fluctuations, distorting pulse timing and amplitude repeatability. Consequently, precise multi-level stimulation remains challenging, and microfluidic MC testbeds remain largely restricted to binary on-off keying. Here, we experimentally characterise and physically model a flow-invariant microfluidic waveform generator based on cross-junction hydrodynamic gating and symmetric passive mixing. Co-regulating supply and gating streams at constant channel flow independently controls pulse amplitude, duration, and spacing down to sub-second scales. Multi-station Beer-Lambert absorbance imaging shows that discrete timing quantisation in the external controller, amplified by dispersive pulse-width sensitivity, dominates downstream peak variance and inflates amplitude noise nearly fourfold above the sub-$0.5\%$ full-scale fluidic baseline. Using off-the-shelf pressure control, we demonstrate error-free 8-ary concentration shift keying (8-CSK) up to $0.59~\text{bit~s}^{-1}$ and characterise dispersive inter-symbol interference (ISI) at $0.98~\text{bit~s}^{-1}$. We then formulate a three-parameter transport model coupling an asymmetric state-retaining gate equation to transient Taylor-Aris dispersion. Calibrated solely on isolated pulses, the model reproduces merged pulse trains and multi-level waveforms, predicts symbol-by-symbol ISI shifts, and enables a training-free single-tap decision-feedback equaliser that cuts downstream symbol errors nearly ninefold. Lastly, propagating our jitter-sensitivity law up to \SI{10}{cm} yields closed-form timing rules for on-chip waveform delivery and multi-level MC.\par}
  \vspace{5pt}
  {\footnotesize\noindent\textbf{Keywords:} microfluidics, hydrodynamic gating, concentration waveform generation, molecular communication, concentration shift keying, Taylor-Aris dispersion, inter-symbol interference\par}
  \vspace{4pt}
  \noindent\rule{\textwidth}{0.5pt}
  \vspace{12pt}
\end{@twocolumnfalse}}]

\section{Introduction}
\label{sec:intro}

Living cells process information encoded not merely in the chemical identity of signalling molecules, but also in the amplitude, duration, and frequency of transient concentration waveforms~\cite{bennett2008metabolic,hersen2008hog,nakano2013book,akan2017fundamentals}. Reproducing such spatiotemporal chemical signals with high fidelity on a chip is a foundational requirement across two converging fields. In quantitative microfluidics and systems biology, programmable chemical waveform generators are required to probe dynamic receptor pathways, metabolic oscillations, transcriptional filtering, and biosensor kinetics under well-defined shear and mass-transport conditions~\cite{bennett2008metabolic,hersen2008hog,tay2010nfkb,squires2008stick,olofsson2005waveform,kuczenski2007pressure,azizi2008pcm,guo2020multichannel}. Similarly, in engineered molecular communication (MC), which serves as the main communication paradigm for the Internet of Bio-Nano Things where synthetic micro/nanoscale devices and engineered cells exchange chemical messages in fluidic environments~\cite{akyildiz2015iobnt,kuscu2021iobnt}, the ability of a transmitter to shape the concentration, width, and timing of molecular pulses directly determines the accessible modulation alphabet, concentration resolution, and channel capacity~\cite{kuran2011modulation,farsad2016survey,jamali2019tutorial,zadeh2023pulse}.

Despite extensive theoretical research on modulation, channel modelling, and sequence detection in MC~\cite{farsad2016survey,jamali2019tutorial,kuscu2019survey}, including pulse-shaping schemes based on multi-diffusivity particle mixtures~\cite{wicke2023particle}, nonlinear chemical reaction networks~\cite{deng2017ffl,bi2020chemical}, and enzymatic or reactive signal clearance~\cite{kuran2013tunnel,noel2014enzymes}, most analytical models idealise the transmitter as an instantaneous point source. On the experimental side, MC testbeds have progressed from macroscale tabletop plumes and fluidic tubes~\cite{farsad2013tabletop,koo2016mimo,farsad2017pH,unterweger2018magnetic,wang2020liquids,bartunik2023magnetic} to microfluidic channels matching physiological capillary dimensions~\cite{squires2005microfluidics,bicen2013microfluidic,kuscu2018convection,hamidovic2024review} that integrate graphene field-effect biosensors~\cite{kuscu2021graphene}, engineered bacteria~\cite{amerizadeh2021bacterial}, salinity sensors~\cite{angerbauer2023salinity}, chemical reaction gates~\cite{walter2023naturecomm}, or multiphase droplets~\cite{pappalardo2025droplets}. Although multi-level signalling has recently been explored via dual-pump Y-junction salinity mixing~\cite{angerbauer2023salinity} and optical media modulation of photoswitchable proteins in closed-loop tubing~\cite{scherer2026closedloop}, most microfluidic MC demonstrations remain restricted to binary on-off keying, and general on-chip pulse shaping for arbitrary non-photochromic chemical species remains scarce.

A main bottleneck underlying this gap is physical pulse generation~\cite{zadeh2023pulse}. Most fluidic testbeds inject pulses by toggling external solenoid valves, syringe pumps, or a single inlet of a Y-junction~\cite{lotter2023expI,lotter2023expII,kuscu2021graphene}. Modulating a single inlet inevitably alters the total volumetric flow rate in the propagation channel, which couples symbol amplitude directly to advective velocity, disturbs shear-sensitive receivers, and produces slow, poorly repeatable concentration transitions~\cite{bolhassan2024transmitter}. Optogenetic proton-pump modulators decouple molecular release from bulk flow variations, yet operate around $1~\text{bit~min}^{-1}$~\cite{grebenstein2019optical}. On the other hand, chemical-reaction-based and multi-level microfluidic transmitters have been studied mostly in simulation or at comparatively low switching speeds~\cite{bi2020chemical,bi2022qcsk,walter2023naturecomm}. Microfluidic waveform generators developed for cell-signalling studies, e.g., devices based on laminar interface shifting~\cite{olofsson2005waveform,kuczenski2007pressure,bennett2008metabolic,hersen2008hog}, fluidic pulse-code modulation~\cite{azizi2008pcm}, or elastomeric microvalves~\cite{tay2010nfkb}, offer rapid switching. Among single-layer valveless architectures, cross-junction gated injection and hydrodynamic gating~\cite{jacobson1994gated,chen2010gating,guo2020multichannel} stand out for forming sharp, repeatable chemical pulses entirely within planar channels without integrated membrane valves~\cite{zadeh2023pulse}.

In hydrodynamic gating, a continuous gating stream at a microfluidic cross-junction diverts a chemical supply stream into a waste branch. Transiently reducing the gating flow (gating OFF) admits a controlled fraction of the supply stream into the main channel, whereas restoring the gating flow (gating ON) terminates injection~\cite{jacobson1994gated,chen2010gating,bolhassan2024transmitter}. When the supply and gating flow rates are co-regulated to keep the main-channel flow rate invariant, pulse amplitude, pulse width, and inter-pulse spacing become independently programmable parameters. In our earlier studies, we examined this concept through finite-element simulations under an isolated-pulse approximation~\cite{bolhassan2024transmitter}, reported preliminary optical observations of fixed-amplitude sub-second pulses over $\sim\SI{6}{mm}$ using uncalibrated pixel intensity~\cite{akyol2024nanocom}, and paired the gate with screen-printed pH electrodes for single-point 4-ary concentration shift keying (4-CSK)~\cite{albay2025lowcost}. However, four fundamental questions essential for quantitative microfluidic waveform delivery and high-order MC channel design remained open. Specifically, it has remained unclear (i) what physical mechanism sets the pulse-to-pulse concentration noise floor and limits the number of distinguishable concentration levels, (ii) how state memory in the gate and transient Taylor-Aris dispersion in a rectangular microchannel reshape arbitrary sequences of closely spaced multi-level pulses, (iii) whether a compact physical model calibrated solely on isolated pulses can equalise severe inter-symbol interference (ISI) without empirical channel training, and (iv) how gating durations must scale with dispersion across centimetre-scale microfluidic channels.

\begin{figure*}[!t]
    \centering
    \includegraphics[width=\textwidth]{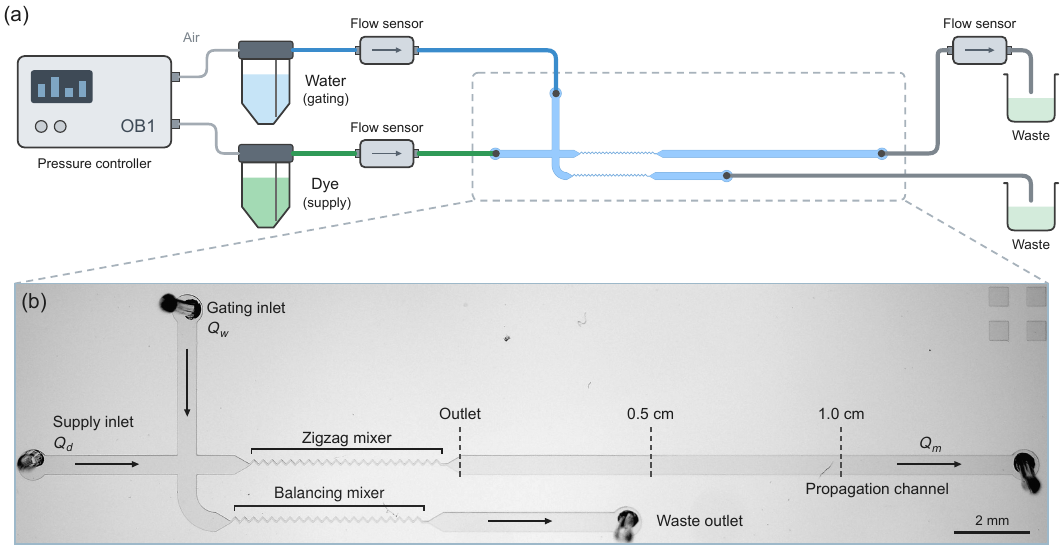}
    \caption{(a) Schematic of the pressure-driven microfluidic hydrodynamic-gating setup with closed-loop inline flow sensors on both inlets and on the propagation-channel outlet. (b) Bright-field micrograph of the planar PDMS/glass chip showing the dye supply inlet ($Q_d$), deionised-water gating inlet ($Q_w$), cross-junction, passive zigzag mixer on the propagation branch, identical hydraulic-resistance-balancing mixer on the waste branch, and the three optical absorbance readout stations (mixer outlet, \SI{0.5}{cm}, and \SI{1.0}{cm}) along the propagation channel ($Q_m = \SI{5.0}{\micro\liter\per\minute}$, scale bar \SI{2}{mm}).}
    \label{fig:setup}
\end{figure*}

In this paper, we address all four questions through calibrated multi-station absorbance microscopy and end-to-end transport modelling on a planar polydimethylsiloxane (PDMS)/glass hydrodynamic-gating chip (Fig.~\ref{fig:setup}). By imaging calibrated dye concentration simultaneously at the mixer outlet and at $0.5$ and \SI{1.0}{cm} downstream under constant propagation flow ($Q_m = \SI{5.0}{\micro\liter\per\minute}$), we separate gate switching dynamics from channel dispersion across gating OFF durations down to \SI{0.2}{s}, gating ON durations down to \SI{0.4}{s}, and 35 steady-state flow-fraction settings. Our measurements show that downstream peak variability is governed not by stochastic fluidic mixing, but by discrete timing quantisation in the pressure-driven flow controller ($\sigma_T = \SI{0.106}{s}$) multiplied by dispersive pulse-width sensitivity. Leveraging the resulting signal repeatability, we demonstrate 8-ary CSK (8-CSK, $3~\text{bits~symbol}^{-1}$) with error-free threshold detection up to $0.59~\text{bit~s}^{-1}$ and characterise the onset of dispersive ISI at $0.98~\text{bit~s}^{-1}$. We then formulate an end-to-end model coupling an asymmetric state-retaining gate equation to transient Taylor-Aris dispersion, validate it across isolated pulses, merged pulse trains, and multi-level waveforms with only three fitted transport parameters, and use it to construct a training-free single-tap decision-feedback equaliser (DFE) that reduces symbol errors at \SI{1.0}{cm} nearly ninefold. Lastly, by propagating our experimental jitter-sensitivity law up to \SI{10}{cm}, we obtain closed-form timing design rules parameterised by channel delay spread.

\section{Experimental}
\label{sec:setup}

\subsection{Device Architecture and Flow-Invariant Gating Principle}
\label{sec:architecture}

The microfluidic waveform generator (Fig.~\ref{fig:setup}b) consists of a planar four-port cross-junction fed by a supply inlet at volumetric flow rate $Q_d$ and an orthogonal gating-fluid inlet at flow rate $Q_w$. Downstream of the junction, the upper branch passes through a passive zigzag micromixer before expanding into a straight rectangular propagation channel of width $w = \SI{500}{\micro\meter}$, height $h = \SI{70}{\micro\meter}$ (aspect ratio $w/h = 7.14$), and total on-chip length of \SI{14.5}{mm}. Passive laminar zigzag turns (mixer channel width \SI{30}{\micro\meter}) homogenise the lateral concentration interface formed at the cross-junction via diffusion across geometrically folded streamlines before the fluid enters the wider propagation channel. Importantly, the lower waste branch incorporates an identical zigzag mixer segment upstream of the waste port (Fig.~\ref{fig:setup}b). Matching the narrow on-chip mixer geometry across both outlet branches keeps their hydraulic resistances comparable~\cite{oh2012circuit} and suppresses transient back-flow surges during rapid switching, while the downstream propagation channel, inline outlet sensor, and tubing set the steady volumetric split between the propagation channel ($Q_m = \SI{5.0}{\micro\liter\per\minute}$) and waste ($\sim\SI{3.0}{\micro\liter\per\minute}$).

\begin{table}[t]
    \centering
    \caption{Co-regulated inlet flow settings during gating OFF ($\si{\micro\liter\per\minute}$). In the gating ON state ($\alpha = 0$), $(Q_{w,0}, Q_{d,0}) = (5.04, 2.91)\,\si{\micro\liter\per\minute}$, maintaining $Q_m = \SI{5.0}{\micro\liter\per\minute}$ across all states.}
    \label{tab:flows}
    \footnotesize
    \setlength{\tabcolsep}{4.5pt}
    \begin{tabular}{lcccc}
        \toprule
        Operating condition & $Q_w$ & $Q_d$ & $Q_d/(Q_d+Q_w)$ & $\alpha$ \\
        \midrule
        Pulse width \& IPD sweeps & 0.80 & 7.30 & 0.901 & 0.841 \\
        \midrule
        8-CSK symbol 0 & 5.04 & 2.91 & 0.366 & 0.000 \\
        8-CSK symbol 1 & 4.30 & 3.60 & 0.456 & 0.147 \\
        8-CSK symbol 2 & 3.95 & 3.95 & 0.500 & 0.216 \\
        8-CSK symbol 3 & 3.50 & 4.45 & 0.560 & 0.306 \\
        8-CSK symbol 4 & 2.95 & 5.05 & 0.631 & 0.415 \\
        8-CSK symbol 5 & 2.20 & 5.80 & 0.725 & 0.563 \\
        8-CSK symbol 6 & 1.30 & 6.60 & 0.835 & 0.742 \\
        8-CSK symbol 7 & 0.20 & 7.80 & 0.975 & 0.960 \\
        \bottomrule
    \end{tabular}
\end{table}

Concentration waveforms are synthesised by switching between two hydrodynamic states while holding the volumetric flow rate in the propagation channel constant at $Q_m = \SI{5.0}{\micro\liter\per\minute}$. This flow rate corresponds to a cross-sectional mean velocity $u = Q_m/(wh) = \SI{2.38}{\milli\meter\per\second}$ and low-inertia laminar transport ($\mathrm{Re} = \rho u D_h/\eta \approx 0.29$, where $D_h = 2wh/(w+h) = \SI{123}{\micro\meter}$ is the hydraulic diameter). In the \emph{gating ON} (closed-gate) baseline state, the controller maintains $(Q_{w,0}, Q_{d,0}) = (\SI{5.04}{\micro\liter\per\minute}, \SI{2.91}{\micro\liter\per\minute})$, such that the gating water stream ($Q_{w,0} \ge Q_m$) supplies the entire propagation-branch flow and hydrodynamically diverts the supply stream into the waste outlet while clean gating fluid feeds the propagation channel. To emit a pulse (\emph{gating OFF} state) of programmed duration $T_{\mathrm{OFF}}$, both inlet channels switch simultaneously to a pre-calibrated pair $(Q_w, Q_d)$ satisfying $Q_w + Q_d \approx \SI{8.0}{\micro\liter\per\minute}$ (Table~\ref{tab:flows}), which maintains $Q_m = \SI{5.0}{\micro\liter\per\minute}$ in the propagation channel while $\sim\SI{3.0}{\micro\liter\per\minute}$ exits through the waste branch. Restoring $(Q_{w,0}, Q_{d,0})$ for a programmed \emph{gating ON} interval $T_{\mathrm{ON}}$ terminates injection and separates consecutive pulses.

We parameterise the amplitude command during gating OFF by the fractional reduction of the gating stream relative to its full cutoff value, i.e.,
\begin{equation}
    \alpha = \frac{Q_{w,0} - Q_w}{Q_{w,0}},
    \label{eq:alpha}
\end{equation}
where $\alpha = 0$ denotes the fully gated baseline and $\alpha \to 1$ corresponds to undiluted supply injection.

\subsection{Chip Microfabrication}
\label{sec:fabrication}

Devices were fabricated in PDMS bonded to glass via standard SU-8 soft lithography. A 4-inch silicon dioxide wafer was spin-coated with SU-8~3050 negative photoresist at \SI{2000}{rpm} for \SI{90}{s} to define a uniform \SI{70}{\micro\meter} structural layer. Following soft baking at \SI{60}{\celsius} for \SI{2}{min} and \SI{90}{\celsius} for \SI{7}{min}, the microchannel layout was patterned by direct-write UV exposure in a maskless aligner (MLA~100, Heidelberg Instruments), post-exposure baked at \SI{60}{\celsius} for \SI{3}{min} and \SI{90}{\celsius} for \SI{8}{min}, and developed. PDMS prepolymer and curing agent (Sylgard~184, Dow) were mixed at a 10-to-1 mass ratio, degassed under vacuum, cast onto the SU-8 master mould, and cured at \SI{70}{\celsius} for \SI{1}{h} in a vacuum oven. Individual replicas were cut, punched for fluidic access ports, cleaned with isopropyl alcohol, activated by oxygen plasma alongside glass microscope slides, and irreversibly bonded.

\subsection{Fluidic Control and Calibrated Absorbance Readout}
\label{sec:readout}

Pressurised reservoirs containing deionised water (gating stream) and an aqueous commercial green food-dye solution (supply stream, label composition E102 tartrazine, E133 Brilliant Blue FCF, and E202 potassium sorbate) were driven by a dual-channel piezoelectric pressure controller (OB1~MK3+, Elveflow) operated in closed-loop flow-rate mode via inline thermal microfluidic flow sensors (\SIrange{0}{7}{\micro\liter\per\minute} on the gating inlet and \SIrange{0}{80}{\micro\liter\per\minute} on both the supply inlet and propagation-channel outlet, Fig.~\ref{fig:setup}a). Top-view bright-field videos ($3840 \times 2160$~pixels, calibrated spatial scale \SI{5.66}{\micro\meter}\,pixel$^{-1}$) were acquired at $30~\text{frames~s}^{-1}$ under constant LED trans-illumination using an integrated digital microscope camera (MRCL700, Microqubic).

Concentration time series were extracted at three axial stations along the propagation channel (Fig.~\ref{fig:setup}b), namely immediately after the zigzag mixer expansion ($x_s = \SI{0}{cm}$, referred to as the \emph{mixer outlet}, which serves as the MC transmitter output) and at $x_s = \SI{0.5}{cm}$ and \SI{1.0}{cm} downstream, corresponding to mean convective transit times $x_s/u = \SI{2.10}{s}$ and \SI{4.20}{s}. Because the triarylmethane blue chromophore component of the green dye (E133 Brilliant Blue FCF, peak absorption near \SI{629}{nm}) absorbs strongly within the camera's red spectral band while yellow E102 tartrazine (peak near \SI{425}{nm}) and E202 potassium sorbate have negligible red absorption, pixel-wise decadic absorbance was evaluated in the red channel as $A_{\mathrm{px}} = -\log_{10}(I/I_0)$ over a line region of interest (ROI) drawn across the channel at each station (75 pixels, i.e., \SI{0.42}{mm} of the \SI{0.50}{mm} width, excluding the wall edges), where $I$ is instantaneous linearised pixel intensity and $I_0$ is the water-filled reference intensity recorded in the closed-gate state. Averaging $A_{\mathrm{px}}$ across each ROI prior to normalisation preserves Beer-Lambert linearity with cross-sectionally averaged dye concentration, unlike raw intensity averaging. Across the channel depth $h = \SI{70}{\micro\meter}$, undiluted supply solution yielded a water-referenced full-scale optical density $A_{100} = -\log_{10}(I_{100}/I_0)$ of $1.14$ at the outlet, $1.16$ at \SI{0.5}{cm}, and $1.51$ at \SI{1.0}{cm} in the steady-state calibration stills ($1.12$, $1.16$, and $1.56$ for the in-channel session references, with log-intensities $-\log_{10}(I_{\mathrm{lin}})$ of the gamma-linearised red channel at \SI{1.0}{cm} rising from $0.396$ for pure water to $1.904$ for undiluted dye), and normalised concentration was expressed as $c = 100 \times A_{\mathrm{ROI}}/A_{100}$~[\%]. To account for station-dependent differences in optical camera response and stray light across the \SI{21.7}{mm} field of view, steady-state calibration images acquired across 35 spatially uniform concentration mixtures were used to map the normalised readouts at the outlet and \SI{0.5}{cm} onto the \SI{1.0}{cm} reference scale. A residual baseline (2nd percentile of each recording) was subtracted, and traces were smoothed with a moving-average boxcar of \SI{0.1}{s} (3 frames) for pulse-width and inter-pulse delay (IPD) characterisation and \SI{0.2}{s} (6 frames) for repeatability, communication, and transport-model analyses.

\section{Results and discussion}
\label{sec:characterization}

\subsection{Steady-State Gating Curve and Continuous Amplitude Programmability}
\label{sec:gatingcurve}

\begin{figure}[t]
    \centering
    \includegraphics[width=\columnwidth]{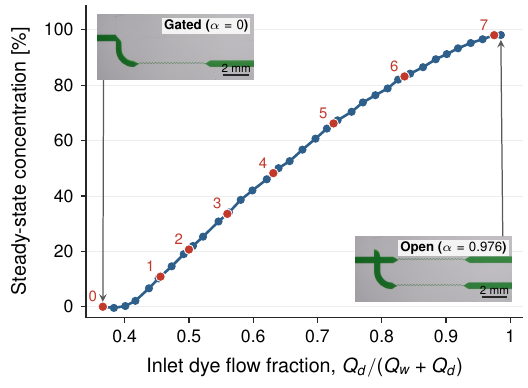}
    \caption{Steady-state hydrodynamic gating curve showing normalised concentration in the propagation channel versus inlet dye flow fraction $Q_d/(Q_w + Q_d)$ at constant main-channel flow rate $Q_m = \SI{5.0}{\micro\liter\per\minute}$ ($Q_w + Q_d \approx \SI{8.0}{\micro\liter\per\minute}$, 35 steady-state settings). Red circles mark the eight concentration levels used for 8-CSK (Symbols~0 to 7, Table~\ref{tab:flows}). Insets show bright-field micrographs of the cross-junction and dual zigzag mixers in the fully gated state ($\alpha = 0$, $Q_d/(Q_w + Q_d) = 0.366$, coinciding with Symbol~0) and at the highest recorded open setting ($\alpha = 0.976$, $Q_d/(Q_w + Q_d) = 0.985$, $98.1\%$, immediately adjacent to Symbol~7 at $\alpha = 0.960$). Scale bars represent \SI{2}{mm}.}
    \label{fig:gating}
\end{figure}

To establish the static transfer relationship between co-regulated inlet flow rates and delivered solute concentration at constant main-channel flow ($Q_m = \SI{5.0}{\micro\liter\per\minute}$), we recorded steady-state channel absorbance across 35 inlet flow settings spanning $Q_d/(Q_w + Q_d) \in [0.366, 0.985]$ (Fig.~\ref{fig:gating}). Below a critical inlet dye fraction of $\approx 0.40$, the gating water stream maintains complete hydrodynamic cutoff at the cross-junction, deflecting the entire supply stream into the balanced waste branch and holding the propagation-channel concentration at zero (upper-left micrograph, Fig.~\ref{fig:gating}). Above this threshold, a laminar filament of supply solution enters the upper zigzag mixer alongside gating water and is homogenised into a uniform downstream concentration.

Between inlet dye fractions of $0.45$ and $0.80$, the steady-state channel concentration rises smoothly and nearly linearly at $\approx 2.0$~percentage points (pp, i.e., \% of full-scale concentration) per $0.01$ increment in dye flow fraction. Above $Q_d/(Q_w + Q_d) \approx 0.90$, where the residual water stream becomes thin relative to the cross-junction width, the transfer curve exhibits gentle saturation with less than half its mid-range slope, reaching $98.1\%$ at the highest recorded dye fraction of $0.985$ ($\alpha = 0.976$, lower-right micrograph in Fig.~\ref{fig:gating}). Because this static gating curve is smooth, single-valued, and monotonic while $Q_m$ remains fixed, arbitrary steady-state or pulsed concentration targets can be selected directly by interpolating $(Q_w, Q_d)$ along Fig.~\ref{fig:gating}, as indicated for the eight-level 8-CSK symbol alphabet ($\alpha \in [0, 0.960]$, Table~\ref{tab:flows}).

\subsection{Pulse-Width Modulation Limits and Dispersive Peak Attenuation}
\label{sec:pulsewidth}

\begin{figure*}[t]
    \centering
    \includegraphics[width=\textwidth]{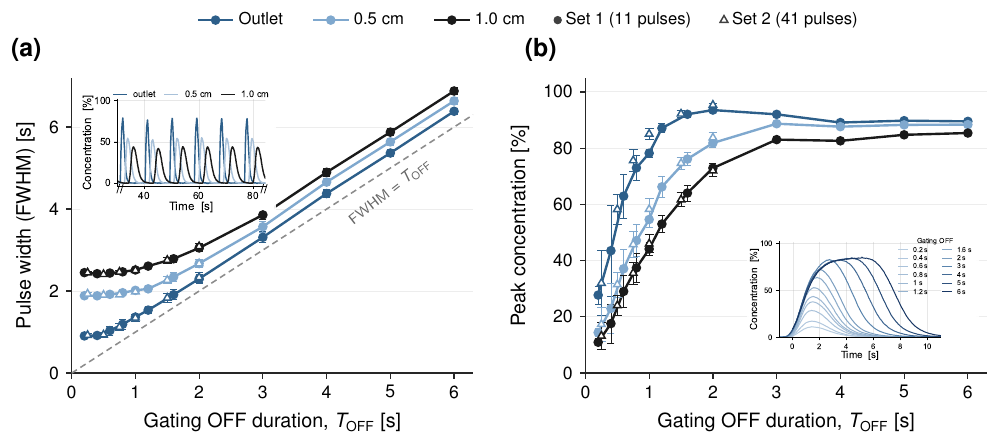}
    \caption{Control of isolated pulse duration and amplitude via gating OFF duration $T_{\mathrm{OFF}}$ ($\alpha = 0.841$, static plateau $91.2\%$, $T_{\mathrm{ON}} \approx \SI{8}{s}$). (a) Full width at half maximum (FWHM) and (b) peak concentration at the mixer outlet, \SI{0.5}{cm}, and \SI{1.0}{cm} for Set~1 ($11$ pulses per recording for $T_{\mathrm{OFF}} \ge \SI{0.4}{s}$ and $10$ pulses at \SI{0.2}{s}, $T_{\mathrm{OFF}} \in [0.2, 6]\,\si{s}$, filled circles) and Set~2 ($41$ pulses per recording for $T_{\mathrm{OFF}} \ge \SI{0.5}{s}$ and $40$ pulses at \SI{0.25}{s}, $T_{\mathrm{OFF}} \in [0.25, 2]\,\si{s}$, open triangles). Error bars denote $\pm 1\,\mathrm{SD}$ across repeated pulses. The dashed line in (a) marks $\mathrm{FWHM} = T_{\mathrm{OFF}}$, while insets show representative multi-station traces at $T_{\mathrm{OFF}} = \SI{1}{s}$ in (a) and ensemble-mean pulses at \SI{1.0}{cm} across all $T_{\mathrm{OFF}}$ values in (b).}
    \label{fig:pulsewidth}
\end{figure*}

We next characterised dynamic pulse formation at $\alpha = 0.841$ ($91.2\%$ steady-state plateau) by sweeping $T_{\mathrm{OFF}}$ from \SI{0.2}{s} to \SI{6.0}{s} at $T_{\mathrm{ON}} \approx \SI{8}{s}$ (Set~1, $11$ pulses per recording), complemented by a higher-sample-count sweep over $T_{\mathrm{OFF}} \in [0.25, 2.0]\,\si{s}$ (Set~2, $41$ pulses per recording). As shown in Fig.~\ref{fig:pulsewidth}a, for $T_{\mathrm{OFF}} \gtrsim \SI{1.5}{s}$, pulse full width at half maximum (FWHM) tracks $T_{\mathrm{OFF}}$ linearly with near-unity slope across all three stations, exceeding $T_{\mathrm{OFF}}$ by less than \SI{1.0}{s} for $T_{\mathrm{OFF}} \ge \SI{3}{s}$. At shorter gating durations, however, FWHM approaches station-dependent floors of \SI{0.91}{s} at the outlet, \SI{1.89}{s} at \SI{0.5}{cm}, and \SI{2.45}{s} at \SI{1.0}{cm}, reproduced consistently in Set~2. Whereas the \SI{0.91}{s} floor at the outlet reflects the finite hydrodynamic switching and mixer-residence time of the gate, the higher downstream floors arise from advection-dispersion pulse broadening along the propagation channel. Consequently, reducing $T_{\mathrm{OFF}}$ below \SI{1.0}{s} changes downstream FWHM by less than \SI{0.15}{s} and acts mainly as an injected-solute-mass (i.e., peak-amplitude) control parameter.

Fig.~\ref{fig:pulsewidth}b quantifies the corresponding peak-concentration variation across all three stations. At $T_{\mathrm{OFF}} = \SI{0.2}{s}$, gate closure interrupts the rising concentration transient before steady state is reached, limiting the outlet peak to $28\%$, while axial dispersion dilutes this narrow solute plug to $14\%$ at \SI{0.5}{cm} and $11\%$ at \SI{1.0}{cm} (a $60\%$ relative drop from the outlet). Extending $T_{\mathrm{OFF}}$ to \SI{2.0}{s} raises the outlet peak to $94\%$ (slightly above the $89\%$ to $92\%$ outlet plateaus of the \SIrange{3.0}{6.0}{s} recordings around the $91.2\%$ static value due to small run-to-run baseline variation) and the \SI{1.0}{cm} peak to $73\%$ ($22\%$ attenuation). For $T_{\mathrm{OFF}} \ge \SI{3.0}{s}$ at the outlet and \SI{0.5}{cm}, and $T_{\mathrm{OFF}} \ge \SI{4.0}{s}$ at \SI{1.0}{cm}, the pulses develop flat-topped plateaus (Fig.~\ref{fig:pulsewidth}b, inset) and saturate at $83\%$ to $85\%$ at \SI{1.0}{cm} ($5\%$ to $10\%$ attenuation from the outlet across $T_{\mathrm{OFF}} \in [3.0, 6.0]\,\si{s}$). Noticeably, the pulse-to-pulse peak standard deviation (SD, error bars in Fig.~\ref{fig:pulsewidth}b) is largest along the steep rising flank ($T_{\mathrm{OFF}} \in [0.4, 1.2]\,\si{s}$) and diminishes sharply once plateaus form. Selecting $T_{\mathrm{OFF}} = \SI{2.0}{s}$ for multi-level communication captures $85\%$ of the asymptotic peak amplitude at \SI{1.0}{cm} while maintaining a compact pulse footprint and $\sigma_{\mathrm{peak}} \approx 1.5$~pp.

\subsection{Inter-Pulse Periodicity and Dispersive Pulse Overlap}
\label{sec:ipd}

\begin{figure*}[t]
    \centering
    \includegraphics[width=\textwidth]{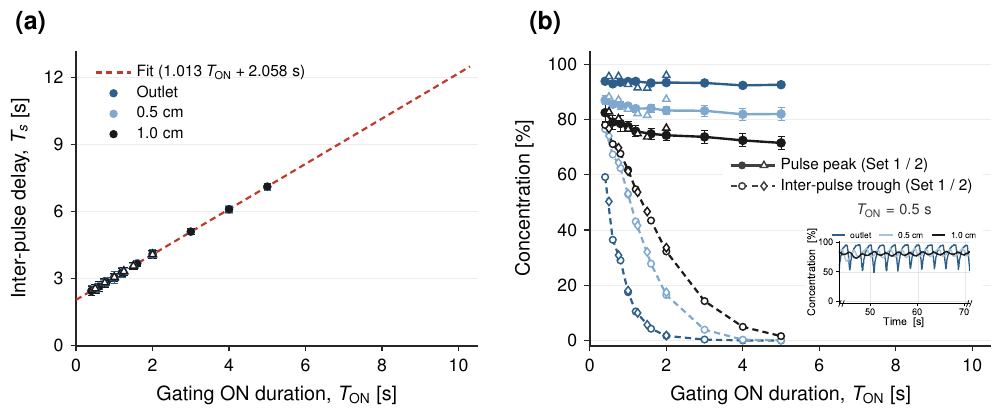}
    \caption{Preservation of pulse timing versus dispersive loss of concentration clearance as a function of gating ON duration $T_{\mathrm{ON}}$ ($T_{\mathrm{OFF}} = \SI{2.0}{s}$, $\alpha = 0.841$). (a) Peak-to-peak inter-pulse delay $T_s$ across all stations for Set~1 ($T_{\mathrm{ON}} \in [0.4, 5.0]\,\si{s}$, $13$ pulses per recording, filled circles) and Set~2 ($T_{\mathrm{ON}} \in [0.5, 2.0]\,\si{s}$, $43$ pulses per recording, open triangles), overlaid with the least-squares fit $T_s = 1.013\,T_{\mathrm{ON}} + \SI{2.058}{s}$ (crimson dashed line). (b) Corresponding mean pulse peak concentration (solid curves with filled circles for Set~1 and open triangles for Set~2) and inter-pulse trough concentration (dashed curves with open circles for Set~1 and open diamonds for Set~2) at the outlet, \SI{0.5}{cm}, and \SI{1.0}{cm}. The inset shows continuous multi-station waveforms at $T_{\mathrm{ON}} = \SI{0.5}{s}$, where downstream pulses merge into a small-ripple oscillation atop an elevated baseline.}
    \label{fig:ipd}
\end{figure*}

To evaluate how closely consecutive pulses can be transmitted without losing timing integrity or baseline clearance, we fixed $T_{\mathrm{OFF}} = \SI{2.0}{s}$ ($\alpha = 0.841$) and swept $T_{\mathrm{ON}}$ from \SI{0.4}{s} to \SI{5.0}{s} in Set~1 ($13$ pulses per recording) and from \SI{0.5}{s} to \SI{2.0}{s} in Set~2 ($43$ pulses per recording, Fig.~\ref{fig:ipd}). Measuring the inter-pulse delay (IPD, $T_s$) between successive concentration peaks yields a single station-invariant linear relation across Set~1,
\begin{equation}
    T_s = (1.0126 \pm 0.0015)\,T_{\mathrm{ON}} + (2.0583 \pm 0.0038)~\text{s},
    \label{eq:ipd}
\end{equation}
with maximum residuals below \SI{0.027}{s}, while Set~2 falls within \SI{0.013}{s} of the same line (Fig.~\ref{fig:ipd}a). Across all recordings, mean IPDs at the outlet, \SI{0.5}{cm}, and \SI{1.0}{cm} agree to within \SI{0.036}{s} ($\sim 1$ camera frame). Together with the constant propagation-channel flow rate, this station-invariant timing is consistent with flow-invariant gating without advective velocity modulation, in which the propagation channel acts as a linear time-invariant (LTI) channel that preserves pulse periodicity even when adjacent pulses strongly overlap.

In contrast, concentration clearance between pulses degrades substantially with distance as $T_{\mathrm{ON}}$ decreases (Fig.~\ref{fig:ipd}b). Plotting both the mean pulse peak and the inter-pulse trough concentration on the $0\%$ to $100\%$ scale shows how dispersive pulse overlap compresses the peak-to-trough concentration swing. At the mixer outlet, troughs return below $2\%$ for $T_{\mathrm{ON}} \ge \SI{2.0}{s}$, whereas at $T_{\mathrm{ON}} = \SI{0.4}{s}$ incomplete gate closure ($\sim\SI{1.3}{s}$ fall time from $90\%$ to $10\%$) leaves a $59\%$ trough. Downstream at \SI{1.0}{cm}, Taylor-Aris dispersion stretches trailing pulse tails into subsequent symbol slots, such that the inter-pulse trough remains at $32\%$ for $T_{\mathrm{ON}} = \SI{2.0}{s}$ and drops to $1.5\%$ only at $T_{\mathrm{ON}} = \SI{5.0}{s}$. At the same time, tail superposition raises the apparent pulse peaks at \SI{1.0}{cm} from $71.5\%$ ($T_{\mathrm{ON}} = \SI{5.0}{s}$) to $82.5\%$ ($T_{\mathrm{ON}} = \SI{0.4}{s}$), compressing the peak-to-trough swing to only $4.5$~pp at $T_{\mathrm{ON}} = \SI{0.4}{s}$ (Fig.~\ref{fig:ipd}b, where the inset illustrates the merged waveform at $T_{\mathrm{ON}} = \SI{0.5}{s}$).

\subsection{Multi-Level Repeatability and Physical Origin of Concentration Noise}
\label{sec:noise}

\begin{figure*}[t]
    \centering
    \includegraphics[width=\textwidth]{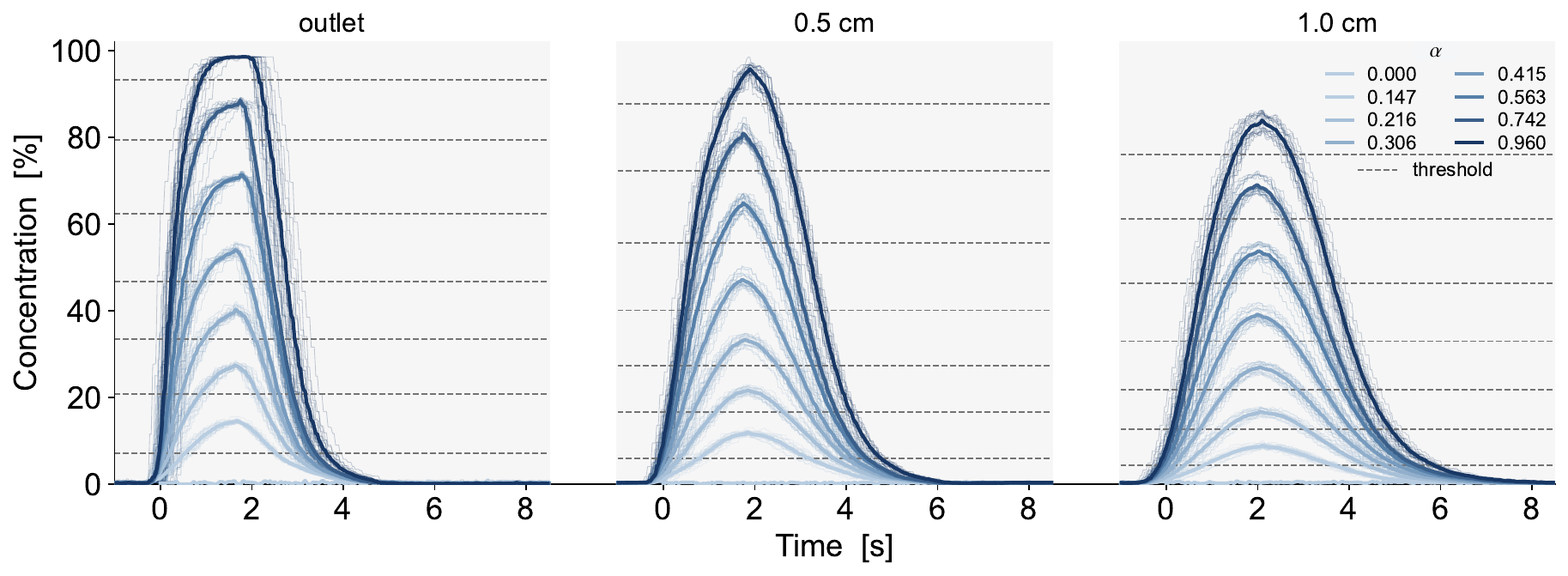}
    \caption{Multi-level waveform reproducibility across the 8-CSK symbol alphabet (Table~\ref{tab:flows}, $T_{\mathrm{OFF}} = \SI{2.0}{s}$, $T_{\mathrm{ON}} \approx \SI{10}{s}$, $21$ pulses per non-zero symbol) at the mixer outlet, \SI{0.5}{cm}, and \SI{1.0}{cm}. Thin traces show individual pulse realisations aligned to gate opening, and bold curves show ensemble means. Horizontal dashed lines mark midpoint decision thresholds used for memoryless 8-CSK detection.}
    \label{fig:repeatability}
\end{figure*}

\begin{figure*}[t]
    \centering
    \includegraphics[width=\textwidth]{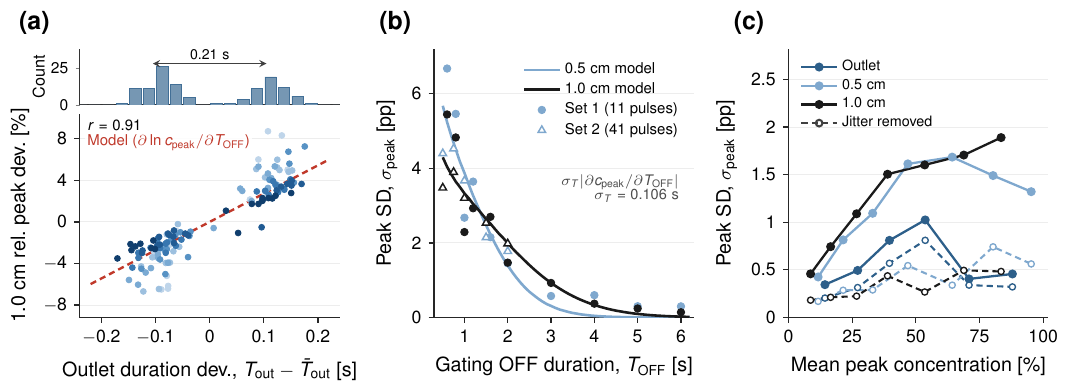}
    \caption{Physical origin of downstream concentration variability. (a) Pulse-by-pulse relative deviation of the \SI{1.0}{cm} peak concentration, $(c_{\mathrm{peak}} - \bar{c}_{\mathrm{peak}})/\bar{c}_{\mathrm{peak}}$, versus outlet pulse-duration deviation $T_{\mathrm{out}} - \bar{T}_{\mathrm{out}}$ across all seven non-zero repeatability symbols after initial warm-up ($N = 123$ pulses, pooled $r = 0.91$, shades denoting Symbols~1 to 7), overlaid with the parameter-free transport-model relative sensitivity slope $\partial\ln c_{\mathrm{peak}}/\partial T_{\mathrm{OFF}} = \SI{0.272}{\per\second}$ (crimson dashed line). The upper marginal histogram shows bimodal quantisation of realised outlet durations separated by \SI{0.21}{s} ($\sigma_T = \SI{0.106}{s}$). (b) Measured downstream peak SD versus $T_{\mathrm{OFF}}$ at \SI{0.5}{cm} and \SI{1.0}{cm} ($\alpha = 0.841$) compared against parameter-free predictions $\sigma_T |\partial c_{\mathrm{peak}}/\partial T_{\mathrm{OFF}}|$ (solid curves). (c) Peak concentration SD across the 8-CSK levels before (solid curves, filled circles) and after linearly regressing out outlet duration jitter (dashed curves, open circles), lowering the \SI{1.0}{cm} peak SD below $0.5$~pp across all levels.}
    \label{fig:noise}
\end{figure*}

High-order concentration modulation requires tight pulse-to-pulse amplitude repeatability across the dynamic range. Fig.~\ref{fig:repeatability} overlays consecutive realisations of each of the eight 8-CSK symbols ($T_{\mathrm{OFF}} = \SI{2.0}{s}$, $T_{\mathrm{ON}} \approx \SI{10}{s}$, Table~\ref{tab:flows}) at the outlet, \SI{0.5}{cm}, and \SI{1.0}{cm}, where measured outlet plateaus for Symbols~1 to 6 sit $3$ to $6$~pp above the separate steady-state gating sweep of Fig.~\ref{fig:gating} due to minor inter-session flow-calibration drift. Individual trajectories cluster closely around their ensemble means. Specifically, across the $14$ to $19$ post-warm-up pulses per symbol at \SI{1.0}{cm}, the peak SD $\sigma_{\mathrm{peak}}$ ranges from $0.46$~pp (Symbol~1) to $1.89$~pp (Symbol~7), whereas adjacent symbol means are separated by at least $7.8$~pp. Midpoint thresholds therefore maintain at least a $3.8\sigma_{\mathrm{peak}}$ noise margin on both sides of every threshold at \SI{1.0}{cm}.

Examining $\sigma_{\mathrm{peak}}$ across stations highlights an unexpected trend. Even though axial dispersion acts as a spatial low-pass filter on concentration fluctuations, $\sigma_{\mathrm{peak}}$ for high-amplitude symbols is substantially larger \emph{downstream} ($1.89$~pp at \SI{1.0}{cm} for Symbol~7) than at the mixer outlet ($0.46$~pp for Symbol~6, with Symbol~7 saturated near $98.5\%$ at the outlet, Fig.~\ref{fig:noise}c). Correlating each pulse's realised FWHM duration at the outlet, $T_{\mathrm{out}}$, against its own downstream peak concentration at $0.5$ and \SI{1.0}{cm} explains this behaviour quantitatively (Fig.~\ref{fig:noise} and Supplementary Table~\ref{tab:s1}). Across the post-warm-up repeatability pulses ($14$ to $19$ pulses per symbol, $N = 123$ total), realised outlet durations exhibit a nearly constant SD of $\sigma_T = \SI{0.106}{s}$ (ranging from \SIrange{0.096}{0.114}{s} across Symbols~1 to 7). As the upper marginal histogram in Fig.~\ref{fig:noise}a shows, $T_{\mathrm{out}}$ does not follow a unimodal Gaussian distribution. Instead, pulses split into two discrete duration modes separated by \SI{0.210}{s} (with only \SI{0.025}{s} spread within each mode), consistent with discrete sampling at a $\sim\SI{0.21}{s}$ control-loop update period in the external pressure/flow controller that is incommensurate with the programmed \SI{2.0}{s} switching command.

At the outlet, a \SI{2.0}{s} pulse has already nearly reached its flat steady-state plateau, so a $\pm\SI{0.10}{s}$ duration perturbation hardly alters its outlet peak. Downstream, however, a \SI{2.0}{s} pulse remains unsaturated (Fig.~\ref{fig:pulsewidth}b), meaning that slightly wider realisations inject proportionally more dye mass and reach higher dispersed peaks. Within individual symbol levels, outlet duration fluctuations explain $75\%$ to $96\%$ of the peak variance at \SI{0.5}{cm} ($r = 0.87$ to $0.98$) and $84\%$ to $97\%$ at \SI{1.0}{cm} ($r = 0.92$ to $0.99$, pooled relative correlation $r = 0.91$, Fig.~\ref{fig:noise}a), where the transport model predicts a level-independent relative sensitivity of $\partial\ln c_{\mathrm{peak}}/\partial T_{\mathrm{OFF}} = \SI{0.272}{\per\second}$ ($27.2\%\,\text{s}^{-1}$), while the measured relative slopes decrease from $50\%\,\text{s}^{-1}$ for Symbol~1 to $19\%\,\text{s}^{-1}$ for Symbol~7 with a mean of $33.3\%\,\text{s}^{-1}$. Furthermore, using the transport model developed in Section~\ref{sec:model} with zero free noise parameters, the first-order error-propagation relation
\begin{equation}
    \sigma_{\mathrm{peak}}(x_s, T_{\mathrm{OFF}}) \approx \sigma_T \left|\frac{\partial c_{\mathrm{peak}}(x_s, T_{\mathrm{OFF}})}{\partial T_{\mathrm{OFF}}}\right|
    \label{eq:jitter_law}
\end{equation}
captures the dependence of $\sigma_{\mathrm{peak}}$ on $T_{\mathrm{OFF}}$ across both pulse-width datasets at $0.5$ and \SI{1.0}{cm}, yielding predicted-to-measured SD ratios of $0.64$ to $1.29$ along the unsaturated flank ($T_{\mathrm{OFF}} \in [0.5, 3.0]\,\si{s}$) before measured fluctuations settle to a $0.14$ to $0.60$~pp baseline at $T_{\mathrm{OFF}} \ge \SI{4.0}{s}$ (Fig.~\ref{fig:noise}b and Supplementary Table~\ref{tab:s1}). Removing the linear contribution of $T_{\mathrm{out}}$ from each repeatability pulse lowers the residual \SI{1.0}{cm} peak SD to $0.18$ to $0.49$~pp across all seven levels (dashed curves in Fig.~\ref{fig:noise}c), consistent with the $0.14$ to $0.37$~pp SD measured directly on plateau-saturated pulses at $T_{\mathrm{OFF}} \ge \SI{4.0}{s}$ (Supplementary Table~\ref{tab:s1}). Evaluated via the continuum noise-matched packing integral $N_{\max} = 1 + \int_0^{c_{\max}} [2\times 3.8\,\sigma(c)]^{-1}\,\mathrm{d}c$ up to $c_{\max} = 83.5\%$ (requiring every decision threshold to sit at least $3.8\sigma$ from both neighbouring levels), eliminating external controller-loop quantisation (e.g., via hardware-timed pneumatic pilot valves) would raise the short-term signal-to-noise upper bound at \SI{1.0}{cm} from $\sim 11$ to $\sim 38$ distinguishable levels (or $\sim 23$ levels under uniform worst-case spacing), at which point the practically realisable alphabet size would instead be governed by flow-controller setpoint resolution and slow inter-session calibration drift.

\subsection{8-Ary Concentration Shift Keying (8-CSK) Demonstration}
\label{sec:communication}

\begin{figure*}[t]
    \centering
    \includegraphics[width=\textwidth]{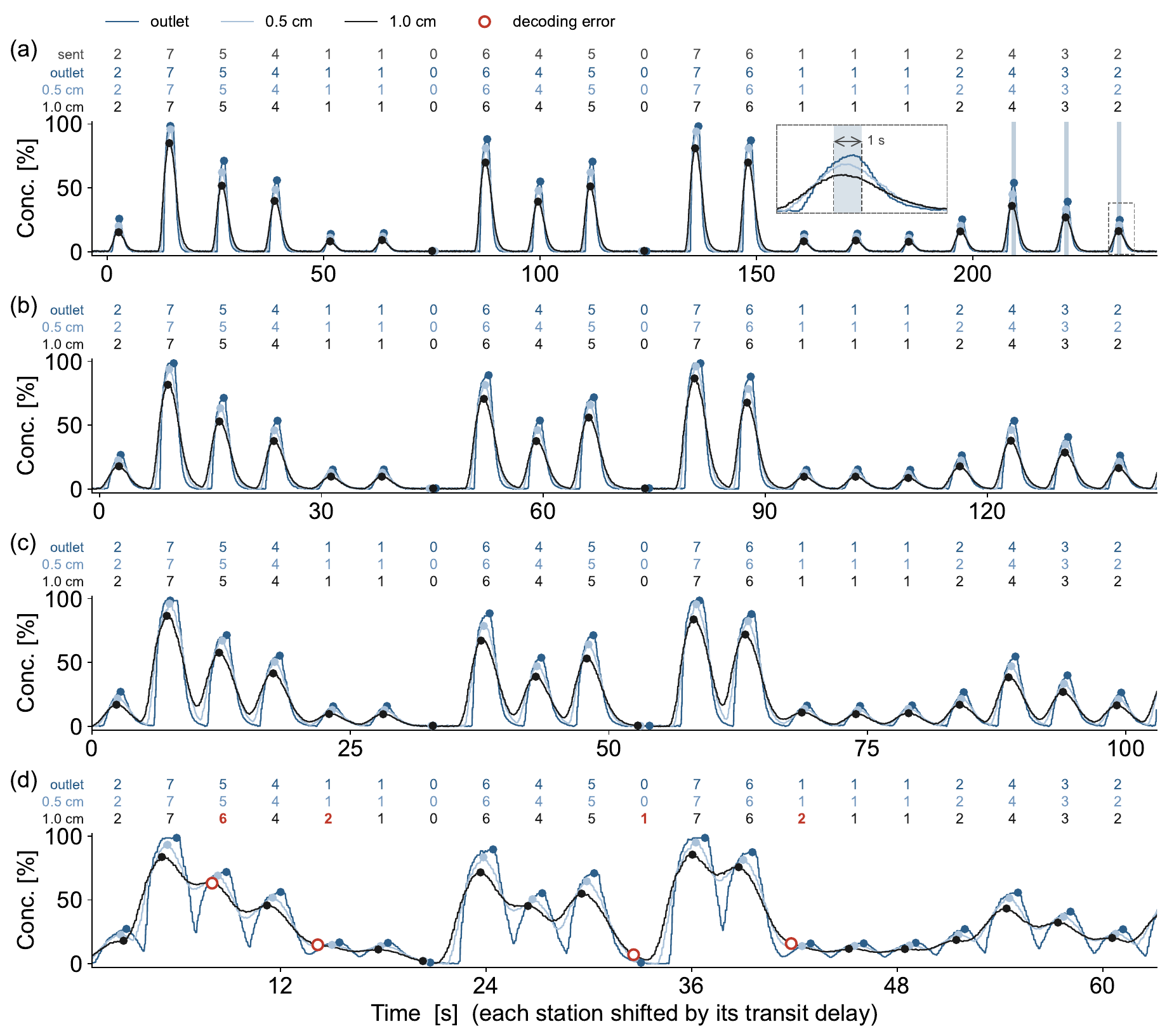}
    \caption{Experimental 8-CSK molecular communication traces at the outlet, \SI{0.5}{cm}, and \SI{1.0}{cm} ($T_{\mathrm{OFF}} = \SI{2.0}{s}$ for Symbols~1 to 7 and gate held closed for Symbol~0) at gating ON intervals of (a) $T_{\mathrm{ON}} = \SI{10}{s}$ ($0.25~\text{bit~s}^{-1}$), (b) \SI{5}{s} ($0.42~\text{bit~s}^{-1}$), (c) \SI{3}{s} ($0.59~\text{bit~s}^{-1}$), and (d) \SI{1}{s} ($0.98~\text{bit~s}^{-1}$). Each station trace is shifted horizontally by its convective transit delay ($x_s/u$, i.e., \SI{2.10}{s} and \SI{4.20}{s}) for visual alignment, and the first 20 symbols of each sequence are displayed. Sent and threshold-decoded symbol indices appear above each panel, where red circles and bold red digits indicate symbol errors and shaded bands in (a) illustrate the \SI{1.0}{s} outlet sampling window.}
    \label{fig:comm}
\end{figure*}

To evaluate end-to-end multi-level data transmission, we encoded pseudo-random 3-bit symbol sequences onto the eight concentration levels of Table~\ref{tab:flows} (natural binary mapping, $T_{\mathrm{OFF}} = \SI{2.0}{s}$ for Symbols~1 to 7 and gate closed for Symbol~0) at four gating ON intervals of $T_{\mathrm{ON}} = 10$, $5$, $3$, and \SI{1}{s}, evaluating the first $100$, $100$, $200$, and $500$ symbols of each recording, respectively. The measured symbol periods $T_s = 12.16$, $7.11$, $5.09$, and \SI{3.07}{s} follow eqn~\eqref{eq:ipd} and correspond to bit rates of $0.25$, $0.42$, $0.59$, and $0.98~\text{bit~s}^{-1}$ (Table~\ref{tab:ber}).

In keeping with low-complexity detection constraints of MC receivers~\cite{kuscu2019survey,kuscu2021graphene}, each symbol was first decoded by comparing the maximum smoothed concentration within a \SI{1.0}{s} sampling window against the fixed midpoint thresholds established in Fig.~\ref{fig:repeatability}. Symbol clock phase and period were estimated from rising edges at the outlet via least squares, and downstream windows were shifted by fixed empirical peak lags of \SI{1.73}{s} (\SI{0.5}{cm}) and \SI{3.77}{s} (\SI{1.0}{cm}). Note that these peak-to-peak lags are $\sim\SI{0.4}{s}$ shorter than the mean convective transit times $x_s/u$ (\SI{2.10}{s} and \SI{4.20}{s}). This offset arises because flat-topped \SI{2.0}{s} pulses at the outlet reach their maximum near the trailing edge of the plateau (\SIrange{1.1}{1.7}{s} after gate opening), whereas channel dispersion rounds the pulse and shifts its peak back toward the pulse centroid. Between the two dispersed downstream stations, the incremental peak lag ($3.77 - 1.73 = \SI{2.04}{s}$) closely matches $\Delta x/u = \SI{2.10}{s}$. Using outlet-referenced clock offsets allows us to isolate dispersive ISI from symbol-synchronisation errors, whereas a standalone downstream receiver can acquire symbol timing from a short synchronisation preamble~\cite{kuscu2019survey}.

\begin{table}[t]
    \centering
    \caption{Experimental 8-CSK bit error rates (BER, natural binary mapping) under memoryless fixed-threshold detection across $N = 100$, $100$, $200$, and $500$ evaluated symbols at four symbol rates, and comparison with training-free 1-tap model decision-feedback equalisation (DFE) at $T_{\mathrm{ON}} = \SI{1}{s}$.}
    \label{tab:ber}
    \footnotesize
    \setlength{\tabcolsep}{2.2pt}
    \begin{tabular}{ccccccc}
        \toprule
        $T_{\mathrm{ON}}$ & $T_s$ & Rate & Symbols & \multicolumn{3}{c}{BER (Symbol errors)} \\
        \cmidrule(lr){5-7}
        {[s]} & {[s]} & {[bit\,s$^{-1}$]} & $N$ & Outlet & \SI{0.5}{cm} & \SI{1.0}{cm} \\
        \midrule
        10 & 12.16 & 0.25 & 100 & 0 (0) & 0 (0) & 0 (0) \\
        5  & 7.11  & 0.42 & 100 & 0 (0) & 0 (0) & 0 (0) \\
        3  & 5.09  & 0.59 & 200 & 0 (0) & 0 (0) & 0 (0) \\
        1  & 3.07  & 0.98 & 500 & $1.3\times 10^{-3}$ (1) & $1.1\times 10^{-2}$ (15) & $1.1\times 10^{-1}$ (123) \\
        \midrule
        \multicolumn{4}{l}{1~s + 1-tap model DFE} & $1.3\times 10^{-3}$ (1) & $5.3\times 10^{-3}$ (6) & $1.1\times 10^{-2}$ (14) \\
        \bottomrule
    \end{tabular}
\end{table}

Fig.~\ref{fig:comm} shows the first 20 symbols of each transmission, and Table~\ref{tab:ber} summarises the resulting bit error rate (BER) performance. At $T_{\mathrm{ON}} = 10$, $5$, and \SI{3}{s} (up to $0.59~\text{bit~s}^{-1}$), all $400$ evaluated symbols ($1200$~bits) are decoded with \emph{zero errors} across all three stations, even though consecutive pulses at $T_{\mathrm{ON}} = \SI{3}{s}$ already overlap noticeably at \SI{1.0}{cm} (Fig.~\ref{fig:comm}c). Complete return to baseline is therefore not required for reliable multi-level reception. At $T_{\mathrm{ON}} = \SI{1}{s}$ ($0.98~\text{bit~s}^{-1}$, Fig.~\ref{fig:comm}d), the mixer outlet still maintains near-error-free operation ($1/500$ symbol errors, $\mathrm{BER} = 1.3\times 10^{-3}$, or $6.7\times 10^{-4}$ with Gray coding), confirming that the hydrodynamic gate itself switches cleanly on \SI{3}{s} cycles. Downstream, however, memoryless threshold errors increase to $15/500$ ($\mathrm{BER} = 1.1\times 10^{-2}$) at \SI{0.5}{cm} and $123/500$ ($\mathrm{BER} = 1.1\times 10^{-1}$, or $8.8\times 10^{-2}$ with Gray coding) at \SI{1.0}{cm}. Every downstream error corresponds to an upward decision bias of $+1$ or $+2$ levels immediately following high-concentration symbols (with Symbol~0 accounting for $76\%$ of bit errors at \SI{0.5}{cm} and $26\%$ at \SI{1.0}{cm}), confirming deterministic dispersive ISI as the main rate-limiting mechanism.

\section{Transport modelling, equalisation and channel design}
\label{sec:model}

\subsection{State-Retaining Gate and Transient Dispersion Model}
\label{sec:model_eqs}

To predict concentration waveforms for arbitrary command sequences and channel lengths beyond the \SI{1.0}{cm} imaging window, we formulate a two-stage physical model that couples gate dynamics at the mixer outlet, $c(0,t)$, to linear advection-dispersion transport along the rectangular microchannel, $c(x_s,t)$.

Let $g(t) \in \{0,1\}$ denote the binary gating state ($g = 1$ during gating OFF and $g = 0$ during gating ON) referenced to transition onset at the mixer outlet, with instantaneous target concentration $c_{\mathrm{in}}(t) = c_{\mathrm{ss}}(\alpha(t))\,g(t)$. Because junction streamline deflection and mixer washout occur at unequal rates, we model $c(0,t)$ through an asymmetric piecewise-linear first-order differential equation that retains its continuous state across switching instants,
\begin{equation}
    \frac{\mathrm{d}c(0,t)}{\mathrm{d}t} = \frac{c_{\mathrm{in}}(t) - c(0,t)}{\tau(t)}, \quad
    \tau(t) =
    \begin{cases}
        \tau_{\mathrm{open}},  & c_{\mathrm{in}}(t) > c(0,t), \\
        \tau_{\mathrm{close}}, & \text{otherwise},
    \end{cases}
    \label{eq:gate}
\end{equation}
where $c_{\mathrm{ss}}(\alpha)$ is the steady-state concentration plateau. For the single-level pulse-width and IPD analyses ($\alpha = 0.841$), $c_{\mathrm{ss}} = 91.2\%$ is obtained directly from the static gating curve (Fig.~\ref{fig:gating}) without fitting, whereas for the multi-level repeatability and 8-CSK analyses (Figs.~\ref{fig:validation}c, \ref{fig:dfe}, and \ref{fig:design}c, and Supplementary Fig.~\ref{fig:s3}), $c_{\mathrm{ss}}$ of each symbol is set to its measured outlet plateau from that session (Fig.~\ref{fig:repeatability}) to account for the $3$ to $6$~pp inter-session offset. Propagating $c(0,t)$ continuously across transitions captures both incomplete opening during short $T_{\mathrm{OFF}}$ commands and incomplete washout during short $T_{\mathrm{ON}}$ intervals, overcoming the isolated-pulse assumption used in our earlier analytical work~\cite{bolhassan2024transmitter}.

Downstream transport along the constant-flow channel ($u = Q_m/(wh)$) is described by convolution with the first-passage residence-time density $f(t, x_s)$,
\begin{equation}
    c(x_s, t) = \int_0^{\infty} c(0, t - t')\,f(t', x_s)\,\mathrm{d}t',
    \label{eq:channel}
\end{equation}
which for one-dimensional advection-dispersion takes the inverse Gaussian form~\cite{kreft1978dispersion,jamali2019tutorial}
\begin{equation}
    f(t, x_s) = \sqrt{\frac{\lambda}{2\pi t^3}}\exp\!\left(-\frac{\lambda(t - \mu)^2}{2\mu^2 t}\right), \quad t > 0,
    \label{eq:ig}
\end{equation}
with mean transit time $\mu(x_s) = x_s/u$, temporal residence-time variance $\sigma^2(x_s) = 2 K_{\mathrm{eff}}(\mu)\,x_s / u^3$ (whose square root $\sigma(x_s)$ defines the root-mean-square (RMS) channel delay spread), and shape parameter $\lambda = \mu^3/\sigma^2$. Because the transit times to our measurement stations (\SI{2.1}{s} and \SI{4.2}{s}) correspond to only $3.5$ and $7.0$ relaxation times of the slowest symmetric transverse diffusion mode across the channel height, $\beta_1^{-1} = h^2/(4\pi^2 D_{\mathrm{eff}}) \approx \SI{0.60}{s}$, the transit-averaged dispersion coefficient has not yet reached its long-time limit, and asymptotic Taylor-Aris theory~\cite{taylor1953dispersion,aris1956dispersion} overestimates dispersion near the inlet. Accordingly, we evaluate the unsteady parallel-plate dispersion coefficient of Gill and Sankarasubramanian at $t = \mu$~\cite{gill1970unsteady,doshi1978dispersion},
\begin{equation}
    K_{\mathrm{eff}}(t) = D_{\mathrm{eff}} + \sum_{m=1}^{\infty} \frac{a_m^2}{2\beta_m}\left[1 - \frac{1 - \mathrm{e}^{-\beta_m t}}{\beta_m t}\right],
    \label{eq:keff}
\end{equation}
where $a_m = 6u/(m^2\pi^2)$ and $\beta_m = (2m)^2\pi^2 D_{\mathrm{eff}}/h^2$. At $x_s = 0.5$ and \SI{1.0}{cm}, $K_{\mathrm{eff}}(\mu)$ reaches $73\%$ and $86\%$ of its steady-state parallel-plate Taylor-Aris limit $D_{\mathrm{eff}} + u^2 h^2/(210 D_{\mathrm{eff}})$~\cite{wooding1960instability}.

\subsection{Calibration, Physical Interpretation of \texorpdfstring{$D_{\mathrm{eff}}$}{D\_eff}, and Validation}
\label{sec:validation}

\begin{table}[t]
    \centering
    \caption{Physical and calibrated parameters of the end-to-end gate and channel transport model.}
    \label{tab:params}
    \footnotesize
    \begin{tabular}{ll}
        \toprule
        Parameter & Value \\
        \midrule
        Channel width, $w$, and height, $h$ & \SI{500}{\micro\meter}, \SI{70}{\micro\meter} \\
        Propagation flow rate, $Q_m$ & \SI{5.0}{\micro\liter\per\minute} \\
        Mean advective velocity, $u = Q_m/(wh)$ & \SI{2.38}{\milli\meter\per\second} \\
        Static gate plateau, $c_{\mathrm{ss}}$ (at $\alpha = 0.841$) & $91.2\%$ (from Fig.~\ref{fig:gating}) \\
        Gate opening time constant$^{\ast}$, $\tau_{\mathrm{open}}$ & $0.303 \pm \SI{0.024}{s}$ \\
        Gate closing time constant$^{\ast}$, $\tau_{\mathrm{close}}$ & $0.594 \pm \SI{0.033}{s}$ \\
        Effective diffusivity$^{\ast}$, $D_{\mathrm{eff}}$ & $(2.08 \pm 0.27)\times 10^{-10}\,\si{\meter\squared\per\second}$ \\
        Transverse P\'{e}clet number, $\mathrm{Pe}_h = uh/D_{\mathrm{eff}}$ & $801$ \\
        \bottomrule
        \multicolumn{2}{l}{\scriptsize $^{\ast}$Calibrated on isolated pulse-width recordings ($\pm 1\,\mathrm{SD}$ across individual runs).}
    \end{tabular}
\end{table}

\begin{figure}[t]
    \centering
    \includegraphics[width=\columnwidth]{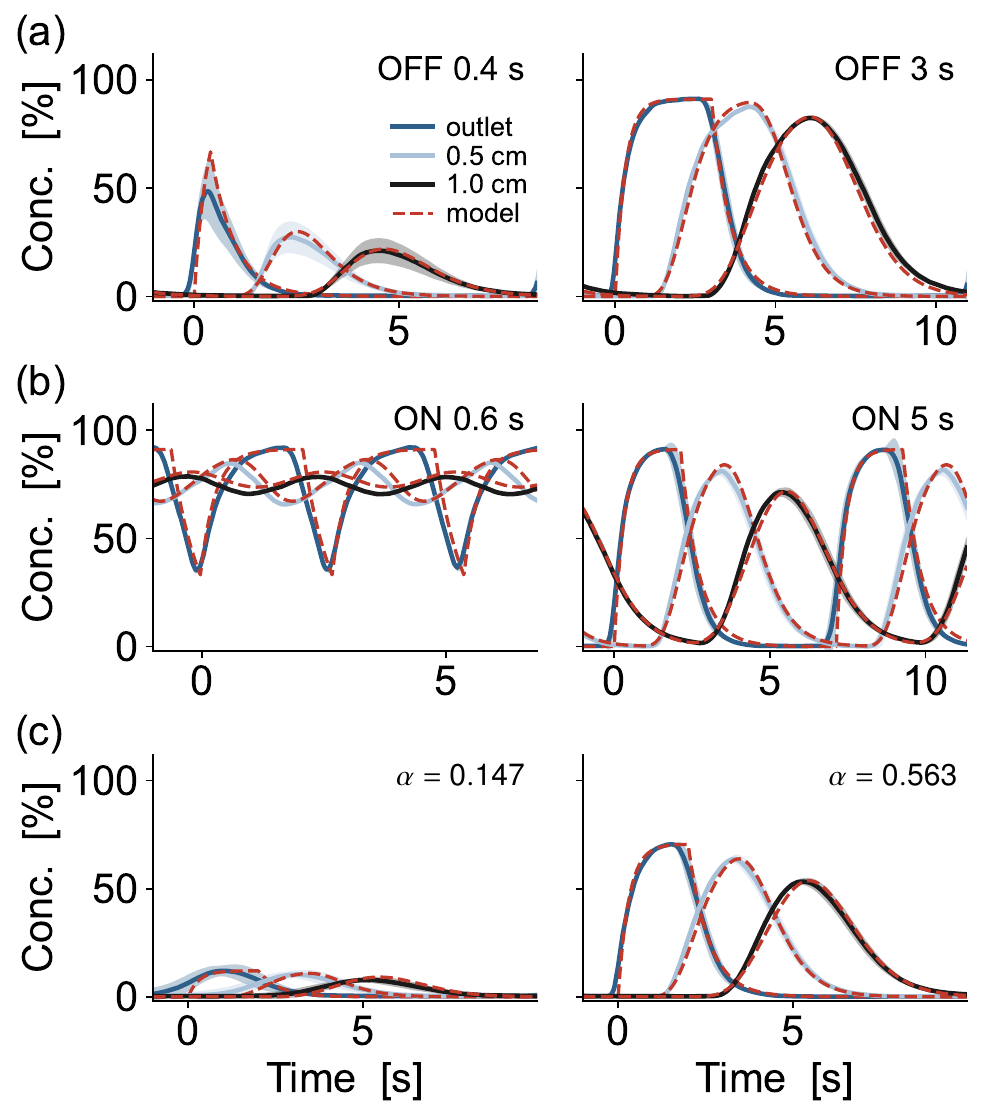}
    \caption{Multi-regime validation of the three-parameter end-to-end transport model (crimson dashed curves) against measured concentration traces (solid curves, mean $\pm 1\,\mathrm{SD}$ shaded) at the outlet, \SI{0.5}{cm}, and \SI{1.0}{cm} for (a) isolated pulses at $T_{\mathrm{OFF}} = \SI{0.4}{s}$ and \SI{3.0}{s} ($\alpha = 0.841$), (b) overlapping and separated pulse trains at $T_{\mathrm{ON}} = \SI{0.6}{s}$ and \SI{5.0}{s} ($T_{\mathrm{OFF}} = \SI{2.0}{s}$, $\alpha = 0.841$), and (c) multi-level repeatability pulses for Symbols~1 and 5 ($\alpha = 0.147$ and $0.563$). Time is referenced to gate opening at the outlet. Panel~(a) belongs to the pulse-width dataset used to calibrate $D_{\mathrm{eff}}$ (with $T_{\mathrm{OFF}} = \SI{0.4}{s}$ outside the $T_{\mathrm{OFF}} \ge \SI{2.0}{s}$ gate-fit subset), whereas the recordings in (b) and (c) were not used to fit any transport parameter.}
    \label{fig:validation}
\end{figure}

Only three transport parameters are fitted (Table~\ref{tab:params}), and gate calibration is decoupled from channel calibration. Fitting eqn~\eqref{eq:gate} to outlet waveforms with $T_{\mathrm{OFF}} \ge \SI{2.0}{s}$ gives $\tau_{\mathrm{open}} = 0.303 \pm \SI{0.024}{s}$ ($10\%$ to $90\%$ rise time of \SI{0.67}{s}) and $\tau_{\mathrm{close}} = 0.594 \pm \SI{0.033}{s}$ ($90\%$ to $10\%$ fall time of \SI{1.31}{s}, RMS residual $2.8$~pp), reflecting the slower hydrodynamic recovery needed for the gating water stream to deflect the supply stream back into the waste branch. Propagating the \emph{measured} outlet traces through eqns~\eqref{eq:channel} to \eqref{eq:keff} across all 18 pulse-width recordings then yields $D_{\mathrm{eff}} = (2.08 \pm 0.27)\times 10^{-10}\,\si{\meter\squared\per\second}$ (joint-fit value, with $\pm\mathrm{SD}$ across individual recordings and overall RMS residual of $2.1$~pp).

The calibrated value of $D_{\mathrm{eff}}$ has a clear fluid-mechanical interpretation. Although the molecular diffusivity of Brilliant Blue FCF in water at room temperature is $D_{\mathrm{mol}} \approx \SI{5.7e-10}{\meter\squared\per\second}$~\cite{syms2017evaporation}, diffusivity enters the \emph{denominator} of shear-induced Taylor-Aris dispersion ($K_{\mathrm{TA}} \propto u^2 h^2 / D$). In a rectangular microchannel of finite aspect ratio ($w/h = 7.14$), no-slip velocity gradients adjacent to the lateral sidewalls introduce additional shear dispersion relative to infinite parallel plates~\cite{dutta2001rectangular,ajdari2006dispersion}. Representing this sidewall-enhanced hydrodynamic spreading within a 1D parallel-plate kernel therefore lowers the effective diffusivity $D_{\mathrm{eff}}$. Because lateral molecular diffusion across the full \SI{500}{\micro\meter} channel width occurs over a much longer timescale ($w^2/D_{\mathrm{mol}} \approx \SI{7.3}{min}$, with slowest symmetric lateral mode $w^2/(4\pi^2 D_{\mathrm{mol}}) \approx \SI{11}{s}$), sidewall dispersion continues to evolve gradually beyond \SI{1.0}{cm}~\cite{ajdari2006dispersion}. Expressing our timing design laws below directly in terms of the channel delay spread $\sigma(x_s)$ keeps those laws general once $\sigma(x_s)$ is evaluated for a given channel cross-section.

Fig.~\ref{fig:validation} compares the coupled model against pulse-width recordings from the $D_{\mathrm{eff}}$ calibration set, including sub-second pulses outside the gate-fit range ($T_{\mathrm{OFF}} = \SI{0.4}{s}$, Fig.~\ref{fig:validation}a), as well as strictly out-of-sample regimes comprising strongly merged IPD pulse trains ($T_{\mathrm{ON}} = \SI{0.6}{s}$, Fig.~\ref{fig:validation}b) and multi-level CSK symbols (Fig.~\ref{fig:validation}c). Downstream RMS errors stay within $0.6$ to $4.9$~pp across all pulse-width and IPD recordings, accurately capturing both baseline accumulation and trough depth under strong ISI (within $4.4$~pp, Fig.~\ref{fig:validation}b). Two systematic residuals point to secondary microfluidic effects. First, for $T_{\mathrm{OFF}} \le \SI{1.0}{s}$ (Fig.~\ref{fig:validation}a, left), measured outlet peaks fall $11$ to $23$~pp below eqn~\eqref{eq:gate} because axial dispersion inside the narrow zigzag mixer broadens sub-second solute plugs upstream of the outlet. Because mixer dispersion lowers the outlet peak without altering the integrated solute plug area, and the downstream peak of a short pulse is governed mainly by its area, the predicted peaks at \SI{1.0}{cm} still match within $2.9$~pp. Second, for Symbol~7 ($\alpha = 0.960$), operating on the gently saturated upper shoulder of the gating curve (Fig.~\ref{fig:gating}) delays concentration decay at the onset of gate closure, causing the linear-gain gate model to underestimate downstream peaks by $5.6$ and $8.3$~pp (Supplementary Fig.~\ref{fig:s3}a).

\subsection{Training-Free Model-Based Decision-Feedback Equalisation}
\label{sec:dfe}

\begin{figure*}[t]
    \centering
    \includegraphics[width=\textwidth]{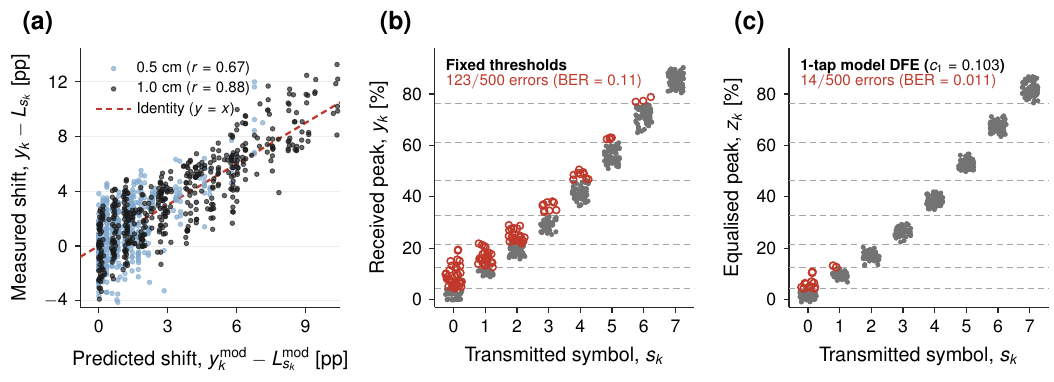}
    \caption{Mechanistic ISI prediction and training-free single-tap decision-feedback equalisation (DFE) for the 500-symbol 8-CSK transmission at $T_{\mathrm{ON}} = \SI{1.0}{s}$ ($0.98~\text{bit~s}^{-1}$). (a) Measured symbol-by-symbol peak shift $y_k - L_{s_k}$ versus the forward-model-predicted shift $y_k^{\mathrm{mod}} - L_{s_k}^{\mathrm{mod}}$ obtained purely from the isolated-pulse-calibrated transport model at \SI{0.5}{cm} ($r = 0.67$) and \SI{1.0}{cm} ($r = 0.88$), plotted with the identity reference ($y = x$). (b) Memoryless fixed-threshold detection at \SI{1.0}{cm} ($123/500$ symbol errors in red circles, with horizontal dashed lines marking midpoint thresholds). (c) Equalised decision variable $z_k = y_k - c_1 L_{\hat{s}_{k-1}}$ using the training-free model tap $c_1 = 0.103$, reducing symbol errors nearly ninefold to $14/500$ ($\mathrm{BER} = 1.1\times 10^{-2}$).}
    \label{fig:dfe}
\end{figure*}

Because linear advection-dispersion superposes consecutive pulses additively while eqn~\eqref{eq:gate} carries residual gate state across symbol boundaries, our calibrated transport model can predict the ISI distorting the $0.98~\text{bit~s}^{-1}$ ($T_{\mathrm{ON}} = \SI{1.0}{s}$, $N = 500$) transmission without fitting any parameters to the communication traces. Fig.~\ref{fig:dfe}a compares the measured amplitude shift of each received symbol above its isolated-pulse mean, $y_k - L_{s_k}$, against the shift $y_k^{\mathrm{mod}} - L_{s_k}^{\mathrm{mod}}$ predicted by running the transmitted sequence through the isolated-pulse-calibrated forward model (where $y_k^{\mathrm{mod}}$ is the model peak inside the $k$-th \SI{1.0}{s} sampling window and $L_{s_k}^{\mathrm{mod}}$ is the model isolated-pulse peak). Without any empirical regression parameters, the model predicts symbol-by-symbol ISI shifts with $r = 0.67$ at \SI{0.5}{cm} and $r = 0.88$ at \SI{1.0}{cm}, reducing the unexplained RMS amplitude spread at \SI{1.0}{cm} from $5.27$~pp to $1.76$~pp, which matches the isolated-pulse repeatability floor (Supplementary Table~\ref{tab:s2}).

To translate this physical predictability into a low-complexity receiver algorithm requiring no channel-estimation overhead~\cite{kuscu2019survey}, we extract a scalar single-tap feedback coefficient $c_1(x_s)$ purely from the forward model by regressing $y_k^{\mathrm{mod}} - L_{s_k}^{\mathrm{mod}}$ onto $L_{s_{k-1}}^{\mathrm{mod}}$ over a simulated random 8-CSK sequence. At $T_s = \SI{3.07}{s}$, this yields $c_1 = 0.000$ at the outlet, $0.029$ at \SI{0.5}{cm}, and $0.103$ at \SI{1.0}{cm} (closely tracking the point-sampled isolated-pulse tail ratios $0.000$, $0.034$, and $0.086$ one symbol period after the peak while accounting for peak displacement within the \SI{1.0}{s} sampling window). Applying the resulting \emph{training-free} single-tap DFE,
\begin{equation}
    z_k = y_k - c_1(x_s)\,L_{\hat{s}_{k-1}},
    \label{eq:dfe}
\end{equation}
where $\hat{s}_{k-1}$ is the previously decoded symbol and $z_k$ is compared against the unchanged isolated-pulse midpoint thresholds, requires only one multiplication and one subtraction per symbol. Eqn~\eqref{eq:dfe} reduces symbol errors at \SI{0.5}{cm} from $15/500$ to $6/500$ ($\mathrm{BER}$ reduced from $1.1\times 10^{-2}$ to $5.3\times 10^{-3}$) and reduces symbol errors at \SI{1.0}{cm} nearly ninefold from $123/500$ (Fig.~\ref{fig:dfe}b) to $14/500$ (Fig.~\ref{fig:dfe}c, $\mathrm{BER}$ reduced from $1.1\times 10^{-1}$ to $1.1\times 10^{-2}$, Table~\ref{tab:ber}), outperforming an empirical tap trained on a 100-symbol pilot block ($13$ versus $19$ errors at \SI{1.0}{cm} and $5$ versus $6$ errors at \SI{0.5}{cm} on the identical 400-symbol test block, Supplementary Table~\ref{tab:s2}).

\subsection{Timing Design Rules and Multi-Level Channel Scaling up to 10 cm}
\label{sec:design}

\begin{figure*}[t]
    \centering
    \includegraphics[width=\textwidth]{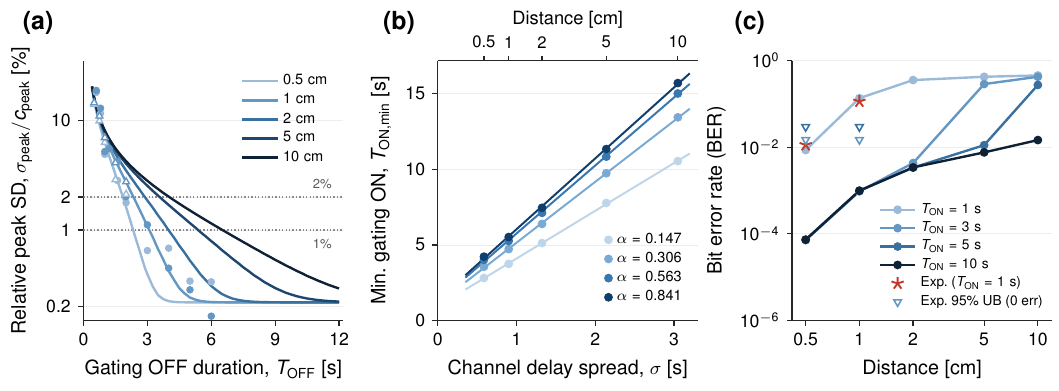}
    \caption{Long-channel timing selection rules and 8-CSK error-rate scaling up to \SI{10}{cm} ($Q_m = \SI{5.0}{\micro\liter\per\minute}$). (a) Relative peak SD $\sigma_{\mathrm{peak}}/c_{\mathrm{peak}}$ versus $T_{\mathrm{OFF}}$ across $x_s \in [0.5, 10]\,\si{cm}$ predicted by propagating representative switching jitter ($\sigma_T = \SI{0.10}{s}$) above an intrinsic $0.2$~pp high-$T_{\mathrm{OFF}}$ floor, overlaid with experimental Set~1 (filled circles) and Set~2 (open triangles) data at $0.5$ and \SI{1.0}{cm}. Dotted horizontal lines indicate $2\%$ and $1\%$ relative-noise design targets. (b) Minimum gating ON interval $T_{\mathrm{ON,min}}$ required for $<1\%$ inter-pulse trough concentration ($T_{\mathrm{OFF}} = \SI{2.0}{s}$) versus channel delay spread $\sigma(x_s)$ (bottom axis) and axial distance (top axis) across four $\alpha$ settings, collapsing onto linear design relations $\kappa(\alpha)\sigma + T_0(\alpha)$. (c) Predicted 8-CSK BER (memoryless threshold detector with physically scaled jitter and ISI) versus distance for $T_{\mathrm{ON}} \in \{1, 3, 5, 10\}\,\si{s}$, compared with experimental BERs at $T_{\mathrm{ON}} = \SI{1}{s}$ (crimson stars) and 95\% one-sided symbol-error-rate upper bounds for the error-free runs ($1 - 0.05^{1/N}$ for $N$ symbols, which also bound the BER, open downward triangles).}
    \label{fig:design}
\end{figure*}

Lastly, we combine the calibrated transport model with our switching-jitter propagation law in eqn~\eqref{eq:jitter_law} to derive practical waveform-design rules across propagation distances $x_s \in [0.5, 10]\,\si{cm}$, over which the channel delay spread $\sigma(x_s)$ grows from \SI{0.59}{s} (\SI{0.5}{cm}) and \SI{0.90}{s} (\SI{1.0}{cm}) to \SI{1.32}{s} (\SI{2}{cm}), \SI{2.14}{s} (\SI{5}{cm}), and \SI{3.05}{s} (\SI{10}{cm}) (extended pulse profiles and multi-level dictionaries are shown in Supplementary Figs.~\ref{fig:s1} to \ref{fig:s3}). Although the short-$T_{\mathrm{OFF}}$ isolated-pulse FWHM floor converges toward the pure Gaussian impulse-response limit $2.35\,\sigma(x_s)$ only as channel dispersion overtakes finite gate width at longer distances (decreasing from $3.0\,\sigma$ at \SI{0.5}{cm} and $2.6\,\sigma$ at \SI{1.0}{cm} to $2.4\,\sigma$, or \SI{7.3}{s}, at \SI{10}{cm}, Supplementary Fig.~\ref{fig:s1}c), selecting $T_{\mathrm{OFF}}$ for repeatable multi-level signalling is governed by the relative peak variability $\sigma_{\mathrm{peak}}/c_{\mathrm{peak}} = \sqrt{(\sigma_T\,\partial c_{\mathrm{peak}}/\partial T_{\mathrm{OFF}})^2 + \sigma_0^2}/c_{\mathrm{peak}}$ (plotted in Fig.~\ref{fig:design}a using a representative rounded jitter SD $\sigma_T = \SI{0.10}{s}$, spanning the \SI{0.097}{s} pulse-width and \SI{0.106}{s} repeatability averages, above a high-$T_{\mathrm{OFF}}$ baseline floor $\sigma_0 = 0.2$~pp). Because longer channels require wider injected solute plugs to approach plateau saturation (Supplementary Fig.~\ref{fig:s1}b), keeping the duration-induced relative SD $\sigma_T |\partial\ln c_{\mathrm{peak}}/\partial T_{\mathrm{OFF}}|$ within $2\%$ or $1\%$ requires scaling $T_{\mathrm{OFF}}$ linearly with delay spread,
\begin{equation}
    T_{\mathrm{OFF}}^{(2\%)} \approx 0.84\,\sigma(x_s) + \SI{1.60}{s}, \qquad
    T_{\mathrm{OFF}}^{(1\%)} \approx 1.63\,\sigma(x_s) + \SI{1.61}{s}
    \label{eq:toff_rule}
\end{equation}
(maximum residual \SI{0.22}{s} across \SIrange{0.5}{10}{cm}, e.g., increasing from \SI{2.3}{s} at \SI{0.5}{cm} to \SI{6.4}{s} at \SI{10}{cm} for the $1\%$ target).

Similarly, when consecutive pulses are defined as fully separated in concentration once the inter-pulse trough drops below $1\%$ of full scale (Supplementary Fig.~\ref{fig:s2}), the minimum required gating ON interval $T_{\mathrm{ON,min}}$ scales linearly with $\sigma(x_s)$ across all concentration settings (Fig.~\ref{fig:design}b),
\begin{equation}
    T_{\mathrm{ON,min}}(\alpha, x_s) \approx \kappa(\alpha)\,\sigma(x_s) + T_0(\alpha),
    \label{eq:ton_min}
\end{equation}
where $(\kappa, T_0)$ increases from $(3.16, \SI{0.94}{s})$ at $\alpha = 0.147$ to $(4.69, \SI{1.35}{s})$ at $\alpha = 0.841$ (residual $\le \SI{0.13}{s}$) and saturates above $\alpha \approx 0.56$, meaning that the highest symbol level sets full-clearance spacing.

To project 8-CSK BER across \SIrange{0.5}{10}{cm} without assuming an artificial distance-independent noise model, we evaluate each symbol's peak noise SD at its model-predicted window peak $y_k^{\mathrm{mod}}$ as $\sigma_{\mathrm{peak}}(y_k^{\mathrm{mod}}, x_s) = \sqrt{a^2 + [b(x_s)\,y_k^{\mathrm{mod}}]^2}$. Here $(a, b_1) = (0.70~\text{pp}, 0.0236)$ is fitted directly to the total peak SD across Symbols~1 to 7 at \SI{1.0}{cm} ($(0.84~\text{pp}, 0.0157)$ at \SI{0.5}{cm}), constituting the only empirical fit parameters outside Table~\ref{tab:params}. Note that $a$ exceeds the high-$T_{\mathrm{OFF}}$ floor $\sigma_0 = 0.2$~pp in Fig.~\ref{fig:design}a because this two-parameter fit across $T_{\mathrm{OFF}} = \SI{2.0}{s}$ symbols absorbs the steeper relative duration sensitivity of the low-amplitude levels noted in Section~\ref{sec:noise}. For $x_s > \SI{1.0}{cm}$, the multiplicative coefficient scales proportionally to the model's relative duration sensitivity, $b(x_s) = b_1\,|\partial\ln c_{\mathrm{peak}}(x_s)/\partial T_{\mathrm{OFF}}| / |\partial\ln c_{\mathrm{peak}}(\SI{1}{cm})/\partial T_{\mathrm{OFF}}|$ (yielding $b = 0.0301$, $0.0346$, and $0.0363$ at $2$, $5$, and \SI{10}{cm}). Fig.~\ref{fig:design}c shows two distinct operating regimes. At short gating ON intervals ($T_{\mathrm{ON}} = 1$, $3$, and \SI{5}{s}), BER remains low up to $x_s \approx 0.5$, $2$, and \SI{5}{cm}, respectively, before rising steeply once dispersive ISI crosses midpoint thresholds. These curves closely match the measured BERs at $T_{\mathrm{ON}} = \SI{1}{s}$ ($8.6\times 10^{-3}$ and $1.4\times 10^{-1}$ versus experimental values of $1.1\times 10^{-2}$ and $1.1\times 10^{-1}$) and remain well below the 95\% confidence upper bounds of the error-free runs at $T_{\mathrm{ON}} \ge \SI{3}{s}$. Notably, low error rates do not require full trough clearance. For instance, at $x_s = \SI{2}{cm}$, $T_{\mathrm{ON}} = \SI{3}{s}$ is less than half of $T_{\mathrm{ON,min}}$ (\SI{7.5}{s}), yet still achieves $\mathrm{BER} = 4.3\times 10^{-3}$ (and zero errors across the 20-symbol illustrative trace in Supplementary Fig.~\ref{fig:s3}c). On the other hand, at $T_{\mathrm{ON}} = \SI{10}{s}$, ISI remains negligible up to \SI{5}{cm} and errors are governed instead by dispersive peak attenuation compressing the 8-CSK level spacing (from an $89\%$ full-scale span at \SI{0.5}{cm} to $29\%$ at \SI{10}{cm} for fixed $T_{\mathrm{OFF}} = \SI{2}{s}$, Supplementary Fig.~\ref{fig:s3}a), which can be compensated at longer distances by increasing $T_{\mathrm{OFF}}$ according to eqn~\eqref{eq:toff_rule}.

\section{Conclusions}
\label{sec:conclusion}

In this work, we experimentally characterised and physically modelled a planar microfluidic concentration waveform generator based on co-regulated hydrodynamic gating and symmetric passive mixing that decouples programmable pulse amplitude, width, and timing from bulk channel flow ($Q_m = \SI{5.0}{\micro\liter\per\minute}$). Multi-station Beer-Lambert absorbance imaging showed that pulse periodicity is conserved to within \SI{0.036}{s} ($\sim 1$ camera frame) along the channel, whereas downstream pulse-to-pulse amplitude variance is governed mainly ($75\%$ to $97\%$ explained variance) by discrete switching-duration jitter in the external flow controller ($\sigma_T = \SI{0.106}{s}$) amplified by dispersive pulse-width sensitivity. Even with off-the-shelf pressure-controller timing, the device supports error-free 8-CSK molecular communication ($3~\text{bits~symbol}^{-1}$) up to $0.59~\text{bit~s}^{-1}$ over \SI{1.0}{cm}, while the underlying fluidic baseline exhibits a residual peak fluctuation below $0.5$~pp once controller timing jitter is accounted for.

Coupling an asymmetric state-retaining gate equation to transient Taylor-Aris dispersion reproduced isolated pulses, merged pulse trains, and multi-level waveforms across all stations using only three calibrated transport parameters. Beyond forward waveform prediction, the isolated-pulse-calibrated transport model enabled a training-free single-tap decision-feedback equaliser that reduced \SI{1.0}{cm} symbol errors at $0.98~\text{bit~s}^{-1}$ nearly ninefold (from $123/500$ to $14/500$), and provided closed-form linear scaling laws relating required gating OFF and ON durations to channel delay spread $\sigma(x_s)$ up to \SI{10}{cm}. Taken together, this flow-invariant microfluidic architecture, mechanistic noise model, and transport-guided equalisation approach provide a practical foundation both for high-order biosensor-integrated MC testbeds (e.g., employing pulse-width, pulse-position, or hybrid concentration-width modulation) and for dynamic chemical stimulation of shear-sensitive biological samples on a chip.

\section*{Author contributions}
Eren Akyol and Iman Mokari Bolhassan contributed equally to this work. \textbf{Eren Akyol} contributed to investigation, methodology, formal analysis, software, data curation, validation, visualisation, and writing (original draft). \textbf{Iman Mokari Bolhassan} contributed to conceptualisation, methodology, investigation, formal analysis, and writing (original draft). \textbf{Murat Kuscu} contributed to conceptualisation, supervision, funding acquisition, project administration, and writing (review and editing).

\section*{Conflicts of interest}
There are no conflicts to declare.

\section*{Data availability}
Calibrated multi-station absorbance time series, steady-state gating calibration data, and Python analysis scripts reproducing the experimental characterisation, transport-model calibration, noise-origin regression, decision-feedback equalisation, and long-channel error-rate analyses are openly available on GitHub at \url{https://github.com/calico-lab/microfluidic-hydrodynamic-gating-mc}. Extended transport-model figures (Supplementary Figs.~\ref{fig:s1} to \ref{fig:s3}) and pulse-by-pulse statistical tables (Supplementary Tables~\ref{tab:s1} and \ref{tab:s2}) are provided in the Supplementary Information appended to this manuscript.

\section*{Acknowledgements}
This work was supported by the Scientific and Technological Research Council of Turkey (TUBITAK) under Grant \#123E516 and Grant \#123C592. The authors acknowledge the use of facilities of the n\textsuperscript{2}STAR-Ko\c{c} University Nanofabrication and Nanocharacterization Center for Scientific and Technological Advanced Research.

\clearpage
\onecolumn
{\footnotesize\setlength{\bibsep}{2pt}
\begin{multicols}{2}
\bibliographystyle{ieeetr}
\bibliography{references}

\begin{thebibliography}{10}

\bibitem{bennett2008metabolic}
M.~R. Bennett, W.~L. Pang, N.~A. Ostroff, B.~L. Baumgartner, S.~Nayak, L.~S.
  Tsimring, and J.~Hasty, ``Metabolic gene regulation in a dynamically changing
  environment,'' {\em Nature}, vol.~454, no.~7208, pp.~1119--1122, 2008.

\bibitem{hersen2008hog}
P.~Hersen, M.~N. McClean, L.~Mahadevan, and S.~Ramanathan, ``Signal processing
  by the {HOG MAP} kinase pathway,'' {\em Proc. Natl. Acad. Sci. U. S. A.},
  vol.~105, no.~20, pp.~7165--7170, 2008.

\bibitem{nakano2013book}
T.~Nakano, A.~W. Eckford, and T.~Haraguchi, {\em Molecular Communication}.
\newblock Cambridge: Cambridge University Press, 2013.

\bibitem{akan2017fundamentals}
O.~B. Akan, H.~Ramezani, T.~Khan, N.~A. Abbasi, and M.~Kuscu, ``Fundamentals of
  molecular information and communication science,'' {\em Proc. IEEE},
  vol.~105, no.~2, pp.~306--318, 2017.

\bibitem{tay2010nfkb}
S.~Tay, J.~J. Hughey, T.~K. Lee, T.~Lipniacki, S.~R. Quake, and M.~W. Covert,
  ``Single-cell {NF-$\kappa$B} dynamics reveal digital activation and analogue
  information processing,'' {\em Nature}, vol.~466, no.~7303, pp.~267--271,
  2010.

\bibitem{squires2008stick}
T.~M. Squires, R.~J. Messinger, and S.~R. Manalis, ``Making it stick:
  convection, reaction and diffusion in surface-based biosensors,'' {\em Nat.
  Biotechnol.}, vol.~26, no.~4, pp.~417--426, 2008.

\bibitem{olofsson2005waveform}
J.~Olofsson, H.~Bridle, J.~Sinclair, D.~Granfeldt, E.~Sahlin, and O.~Orwar, ``A
  chemical waveform synthesizer,'' {\em Proc. Natl. Acad. Sci. U. S. A.},
  vol.~102, no.~23, pp.~8097--8102, 2005.

\bibitem{kuczenski2007pressure}
B.~Kuczenski, P.~R. LeDuc, and W.~C. Messner, ``Pressure-driven spatiotemporal
  control of the laminar flow interface in a microfluidic network,'' {\em Lab
  Chip}, vol.~7, no.~5, pp.~647--649, 2007.

\bibitem{azizi2008pcm}
F.~Azizi and C.~H. Mastrangelo, ``Generation of dynamic chemical signals with
  pulse code modulators,'' {\em Lab Chip}, vol.~8, no.~6, pp.~907--912, 2008.

\bibitem{guo2020multichannel}
Y.~Guo, Z.~Gao, Y.~Liu, S.~Li, J.~Zhu, P.~Chen, and B.-F. Liu, ``Multichannel
  synchronous hydrodynamic gating coupling with concentration gradient
  generator for high-throughput probing dynamic signaling of single cells,''
  {\em Anal. Chem.}, vol.~92, no.~17, pp.~12062--12070, 2020.

\bibitem{akyildiz2015iobnt}
I.~F. Akyildiz, M.~Pierobon, S.~Balasubramaniam, and Y.~Koucheryavy, ``The
  {Internet} of {Bio-Nano Things},'' {\em IEEE Commun. Mag.}, vol.~53, no.~3,
  pp.~32--40, 2015.

\bibitem{kuscu2021iobnt}
M.~Kuscu and B.~D. Unluturk, ``{Internet of Bio-Nano Things}: A review of
  applications, enabling technologies and key challenges,'' {\em ITU J. Future
  Evol. Technol.}, vol.~2, no.~3, pp.~1--24, 2021.

\bibitem{kuran2011modulation}
M.~S. Kuran, H.~B. Yilmaz, T.~Tugcu, and I.~F. Akyildiz, ``Modulation
  techniques for communication via diffusion in nanonetworks,'' in {\em 2011
  IEEE International Conference on Communications (ICC)}, pp.~1--5, IEEE, 2011.

\bibitem{farsad2016survey}
N.~Farsad, H.~B. Yilmaz, A.~W. Eckford, C.-B. Chae, and W.~Guo, ``A
  comprehensive survey of recent advancements in molecular communication,''
  {\em IEEE Commun. Surv. Tutorials}, vol.~18, no.~3, pp.~1887--1919, 2016.

\bibitem{jamali2019tutorial}
V.~Jamali, A.~Ahmadzadeh, W.~Wicke, A.~Noel, and R.~Schober, ``Channel modeling
  for diffusive molecular communication---a tutorial review,'' {\em Proc.
  IEEE}, vol.~107, no.~7, pp.~1256--1301, 2019.

\bibitem{zadeh2023pulse}
M.~{Kahvazi Zadeh}, I.~M. Bolhassan, and M.~Kuscu, ``Microfluidic pulse shaping
  methods for molecular communications,'' {\em Nano Commun. Netw.}, vol.~36,
  p.~100453, 2023.

\bibitem{kuscu2019survey}
M.~Kuscu, E.~Dinc, B.~A. Bilgin, H.~Ramezani, and O.~B. Akan, ``Transmitter and
  receiver architectures for molecular communications: A survey on physical
  design with modulation, coding, and detection techniques,'' {\em Proc. IEEE},
  vol.~107, no.~7, pp.~1302--1341, 2019.

\bibitem{wicke2023particle}
W.~Wicke, R.~C. Felsheim, L.~Brand, V.~Jamali, H.~M. Loos, A.~Buettner, and
  R.~Schober, ``Pulse shaping for {MC} via particle size,'' {\em IEEE Trans.
  Mol. Biol. Multi-Scale Commun.}, vol.~9, no.~2, pp.~227--232, 2023.

\bibitem{deng2017ffl}
Y.~Deng, M.~Pierobon, and A.~Nallanathan, ``A microfluidic feed forward loop
  pulse generator for molecular communication,'' in {\em 2017 IEEE Global
  Communications Conference (GLOBECOM)}, pp.~1--7, IEEE, 2017.

\bibitem{bi2020chemical}
D.~Bi, Y.~Deng, M.~Pierobon, and A.~Nallanathan, ``Chemical reactions-based
  microfluidic transmitter and receiver design for molecular communication,''
  {\em IEEE Trans. Commun.}, vol.~68, no.~9, pp.~5590--5605, 2020.

\bibitem{kuran2013tunnel}
M.~S. Kuran, H.~B. Yilmaz, and T.~Tugcu, ``A tunnel-based approach for signal
  shaping in molecular communication,'' in {\em 2013 IEEE International
  Conference on Communications Workshops (ICC)}, pp.~776--781, IEEE, 2013.

\bibitem{noel2014enzymes}
A.~Noel, K.~C. Cheung, and R.~Schober, ``Improving receiver performance of
  diffusive molecular communication with enzymes,'' {\em IEEE Trans.
  NanoBiosci.}, vol.~13, no.~1, pp.~31--43, 2014.

\bibitem{farsad2013tabletop}
N.~Farsad, W.~Guo, and A.~W. Eckford, ``Tabletop molecular communication: Text
  messages through chemical signals,'' {\em PLoS One}, vol.~8, no.~12,
  p.~e82935, 2013.

\bibitem{koo2016mimo}
B.-H. Koo, C.~Lee, H.~B. Yilmaz, N.~Farsad, A.~Eckford, and C.-B. Chae,
  ``Molecular {MIMO}: From theory to prototype,'' {\em IEEE J. Sel. Areas
  Commun.}, vol.~34, no.~3, pp.~600--614, 2016.

\bibitem{farsad2017pH}
N.~Farsad, D.~Pan, and A.~Goldsmith, ``A novel experimental platform for
  in-vessel multi-chemical molecular communications,'' in {\em 2017 IEEE Global
  Communications Conference (GLOBECOM)}, pp.~1--6, IEEE, 2017.

\bibitem{unterweger2018magnetic}
H.~Unterweger, J.~Kirchner, W.~Wicke, A.~Ahmadzadeh, D.~Ahmed, V.~Jamali,
  C.~Alexiou, G.~Fischer, and R.~Schober, ``Experimental molecular
  communication testbed based on magnetic nanoparticles in duct flow,'' in {\em
  2018 IEEE 19th International Workshop on Signal Processing Advances in
  Wireless Communications (SPAWC)}, pp.~1--5, IEEE, 2018.

\bibitem{wang2020liquids}
J.~Wang, D.~Hu, C.~Shetty, and H.~Hassanieh, ``Understanding and embracing the
  complexities of the molecular communication channel in liquids,'' in {\em
  Proceedings of the 26th Annual International Conference on Mobile Computing
  and Networking (MobiCom '20)}, pp.~1--15, ACM, 2020.

\bibitem{bartunik2023magnetic}
M.~Bartunik, G.~Fischer, and J.~Kirchner, ``The development of a biocompatible
  testbed for molecular communication with magnetic nanoparticles,'' {\em IEEE
  Trans. Mol. Biol. Multi-Scale Commun.}, vol.~9, no.~2, pp.~179--190, 2023.

\bibitem{squires2005microfluidics}
T.~M. Squires and S.~R. Quake, ``Microfluidics: Fluid physics at the nanoliter
  scale,'' {\em Rev. Mod. Phys.}, vol.~77, no.~3, pp.~977--1026, 2005.

\bibitem{bicen2013microfluidic}
A.~O. Bicen and I.~F. Akyildiz, ``System-theoretic analysis and least-squares
  design of microfluidic channels for flow-induced molecular communication,''
  {\em IEEE Trans. Signal Process.}, vol.~61, no.~20, pp.~5000--5013, 2013.

\bibitem{kuscu2018convection}
M.~Kuscu and O.~B. Akan, ``Modeling convection-diffusion-reaction systems for
  microfluidic molecular communications with surface-based receivers in
  {Internet of Bio-Nano Things},'' {\em PLoS One}, vol.~13, no.~2, p.~e0192202,
  2018.

\bibitem{hamidovic2024review}
M.~Hamidovi{\'c}, S.~Angerbauer, D.~Bi, Y.~Deng, T.~Tugcu, and W.~Haselmayr,
  ``Microfluidic systems for molecular communications: A review from theory to
  practice,'' {\em IEEE Trans. Mol. Biol. Multi-Scale Commun.}, vol.~10, no.~1,
  pp.~147--163, 2024.

\bibitem{kuscu2021graphene}
M.~Kuscu, H.~Ramezani, E.~Dinc, S.~Akhavan, and O.~B. Akan, ``Fabrication and
  microfluidic analysis of graphene-based molecular communication receiver for
  {Internet of Nano Things (IoNT)},'' {\em Sci. Rep.}, vol.~11, p.~19600, 2021.

\bibitem{amerizadeh2021bacterial}
A.~Amerizadeh, A.~Mashhadian, M.~Farahnak-Ghazani, H.~Arjmandi, M.~A. Rad,
  A.~Shamloo, M.~Vosoughi, and M.~Nasiri-Kenari, ``Bacterial receiver prototype
  for molecular communication using rhamnose operon in a microfluidic
  environment,'' {\em IEEE Trans. NanoBiosci.}, vol.~20, no.~4, pp.~426--435,
  2021.

\bibitem{angerbauer2023salinity}
S.~Angerbauer, M.~Hamidovi{\'c}, F.~Enzenhofer, M.~Bartunik, J.~Kirchner,
  A.~Springer, and W.~Haselmayr, ``Salinity-based molecular communication in
  microfluidic channels,'' {\em IEEE Trans. Mol. Biol. Multi-Scale Commun.},
  vol.~9, no.~2, pp.~191--206, 2023.

\bibitem{walter2023naturecomm}
V.~Walter, D.~Bi, A.~Salehi-Reyhani, and Y.~Deng, ``Real-time signal processing
  via chemical reactions for a microfluidic molecular communication system,''
  {\em Nat. Commun.}, vol.~14, p.~7188, 2023.

\bibitem{pappalardo2025droplets}
F.~Pappalardo, C.~Panarello, S.~Quattropani, L.~Galluccio, A.~Licciardello,
  R.~Ruffino, G.~Li-Destri, A.~Lombardo, G.~Morabito, and N.~Tuccitto,
  ``Synthetic molecular communication through microfluidic oscillating droplets
  for intrabody physiological data transmission,'' {\em Lab Chip}, vol.~25,
  no.~7, pp.~1707--1717, 2025.

\bibitem{scherer2026closedloop}
M.~Scherer, L.~Brand, L.~Wolf, T.~{tom Dieck}, M.~Sch{\"a}fer, S.~Lotter,
  A.~Burkovski, H.~Sticht, R.~Schober, and K.~Castiglione, ``Closed-loop
  long-term experimental molecular communication system,'' {\em IEEE Trans.
  Mol. Biol. Multi-Scale Commun.}, vol.~12, pp.~22--41, 2026.

\bibitem{lotter2023expI}
S.~Lotter, L.~Brand, V.~Jamali, M.~Sch{\"a}fer, H.~M. Loos, H.~Unterweger,
  S.~Greiner, J.~Kirchner, C.~Alexiou, D.~Drummer, G.~Fischer, A.~Buettner, and
  R.~Schober, ``Experimental research in synthetic molecular
  communications---{Part I}: Overview and short-range systems,'' {\em IEEE
  Nanotechnol. Mag.}, vol.~17, no.~3, pp.~42--53, 2023.

\bibitem{lotter2023expII}
S.~Lotter, L.~Brand, V.~Jamali, M.~Sch{\"a}fer, H.~M. Loos, H.~Unterweger,
  S.~Greiner, J.~Kirchner, C.~Alexiou, D.~Drummer, G.~Fischer, A.~Buettner, and
  R.~Schober, ``Experimental research in synthetic molecular
  communications---{Part II}: Long-range communication,'' {\em IEEE
  Nanotechnol. Mag.}, vol.~17, no.~3, pp.~54--65, 2023.

\bibitem{bolhassan2024transmitter}
I.~M. Bolhassan, A.~Abdali, and M.~Kuscu, ``Microfluidic molecular
  communication transmitter based on hydrodynamic gating,'' {\em IEEE Trans.
  Mol. Biol. Multi-Scale Commun.}, vol.~10, no.~1, pp.~185--196, 2024.

\bibitem{grebenstein2019optical}
L.~Grebenstein, J.~Kirchner, R.~{Stavracakis Peixoto}, W.~Zimmermann,
  F.~Irnstorfer, W.~Wicke, A.~Ahmadzadeh, V.~Jamali, G.~Fischer, R.~Weigel,
  A.~Burkovski, and R.~Schober, ``Biological optical-to-chemical signal
  conversion interface: A small-scale modulator for molecular communications,''
  {\em IEEE Trans. NanoBiosci.}, vol.~18, no.~1, pp.~31--42, 2019.

\bibitem{bi2022qcsk}
D.~Bi and Y.~Deng, ``Microfluidic {QCSK} transmitter and receiver design for
  molecular communication,'' {\em IEEE Trans. Commun.}, vol.~70, no.~9,
  pp.~5837--5852, 2022.

\bibitem{jacobson1994gated}
S.~C. Jacobson, L.~B. Koutny, R.~Hergenr{\"o}der, A.~W. Moore, Jr., and J.~M.
  Ramsey, ``Microchip capillary electrophoresis with an integrated postcolumn
  reactor,'' {\em Anal. Chem.}, vol.~66, no.~20, pp.~3472--3476, 1994.

\bibitem{chen2010gating}
P.~Chen, X.~Feng, J.~Sun, Y.~Wang, W.~Du, and B.-F. Liu, ``Hydrodynamic gating
  for sample introduction on a microfluidic chip,'' {\em Lab Chip}, vol.~10,
  no.~11, pp.~1472--1475, 2010.

\bibitem{akyol2024nanocom}
E.~Akyol, A.~B. Ozturk, I.~M. Bolhassan, and M.~Kuscu, ``Experimental
  characterization of hydrodynamic gating-based molecular communication
  transmitter,'' in {\em Proceedings of the 11th Annual ACM International
  Conference on Nanoscale Computing and Communication (NANOCOM '24)},
  pp.~60--65, ACM, 2024.

\bibitem{albay2025lowcost}
M.~M. Albay, E.~Akyol, F.~Mirlou, L.~Beker, and M.~Kuscu, ``Low-cost
  microfluidic testbed for molecular communications with integrated
  hydrodynamic gating and screen-printed sensors,'' {\em IEEE Trans. Mol. Biol.
  Multi-Scale Commun.}, vol.~11, no.~4, pp.~518--523, 2025.

\bibitem{oh2012circuit}
K.~W. Oh, K.~Lee, B.~Ahn, and E.~P. Furlani, ``Design of pressure-driven
  microfluidic networks using electric circuit analogy,'' {\em Lab Chip},
  vol.~12, no.~3, pp.~515--545, 2012.

\bibitem{kreft1978dispersion}
A.~Kreft and A.~Zuber, ``On the physical meaning of the dispersion equation and
  its solutions for different initial and boundary conditions,'' {\em Chem.
  Eng. Sci.}, vol.~33, no.~11, pp.~1471--1480, 1978.

\bibitem{taylor1953dispersion}
G.~I. Taylor, ``Dispersion of soluble matter in solvent flowing slowly through
  a tube,'' {\em Proc. R. Soc. London, Ser. A}, vol.~219, no.~1137,
  pp.~186--203, 1953.

\bibitem{aris1956dispersion}
R.~Aris, ``On the dispersion of a solute in a fluid flowing through a tube,''
  {\em Proc. R. Soc. London, Ser. A}, vol.~235, no.~1200, pp.~67--77, 1956.

\bibitem{gill1970unsteady}
W.~N. Gill and R.~Sankarasubramanian, ``Exact analysis of unsteady convective
  diffusion,'' {\em Proc. R. Soc. London, Ser. A}, vol.~316, no.~1526,
  pp.~341--350, 1970.

\bibitem{doshi1978dispersion}
M.~R. Doshi, P.~M. Daiya, and W.~N. Gill, ``Three dimensional laminar
  dispersion in open and closed rectangular conduits,'' {\em Chem. Eng. Sci.},
  vol.~33, no.~7, pp.~795--804, 1978.

\bibitem{wooding1960instability}
R.~A. Wooding, ``Instability of a viscous liquid of variable density in a
  vertical {Hele-Shaw} cell,'' {\em J. Fluid Mech.}, vol.~7, no.~4,
  pp.~501--515, 1960.

\bibitem{syms2017evaporation}
R.~R.~A. Syms, ``Rapid evaporation-driven chemical pre-concentration and
  separation on paper,'' {\em Biomicrofluidics}, vol.~11, no.~4, p.~044116,
  2017.

\bibitem{dutta2001rectangular}
D.~Dutta and D.~T. Leighton, Jr., ``Dispersion reduction in pressure-driven
  flow through microetched channels,'' {\em Anal. Chem.}, vol.~73, no.~3,
  pp.~504--513, 2001.

\bibitem{ajdari2006dispersion}
A.~Ajdari, N.~Bontoux, and H.~A. Stone, ``Hydrodynamic dispersion in shallow
  microchannels: The effect of cross-sectional shape,'' {\em Anal. Chem.},
  vol.~78, no.~2, pp.~387--392, 2006.

\end{thebibliography}
\end{multicols}}

\clearpage
\setcounter{section}{0}
\setcounter{figure}{0}
\setcounter{table}{0}
\renewcommand{\thesection}{S\arabic{section}}
\renewcommand{\thefigure}{S\arabic{figure}}
\renewcommand{\thetable}{S\arabic{table}}
\renewcommand{\theHsection}{S\arabic{section}}
\renewcommand{\theHfigure}{S\arabic{figure}}
\renewcommand{\theHtable}{S\arabic{table}}

\fancyhf{}
\fancyhead[L]{\footnotesize\textcolor{black!65}{Supplementary Information \quad|\quad Programmable Concentration Waveforms via Microfluidic Hydrodynamic Gating}}
\fancyhead[R]{\footnotesize\textcolor{black!65}{Akyol, Mokari Bolhassan, and Kuscu}}
\fancyfoot[C]{\footnotesize\thepage}

{\centering\bfseries\Large
Supplementary Information\\[6pt]
\large
Flow-Invariant Programmable Concentration Waveforms via Microfluidic Hydrodynamic Gating for High-Order Molecular Communication\par}
\vspace{6pt}
{\centering\normalsize
Eren Akyol,$^{1,\ast}$ Iman Mokari Bolhassan,$^{1,\ast}$ and Murat Kuscu$^{1,\dagger}$\par}
\vspace{8pt}
\noindent\rule{\textwidth}{0.5pt}
\vspace{6pt}

\section{Extended Transport-Model Waveform Predictions up to 10 cm}
\label{sec:esi_waveforms}

\begin{figure}[!ht]
    \centering
    \includegraphics[width=0.96\textwidth]{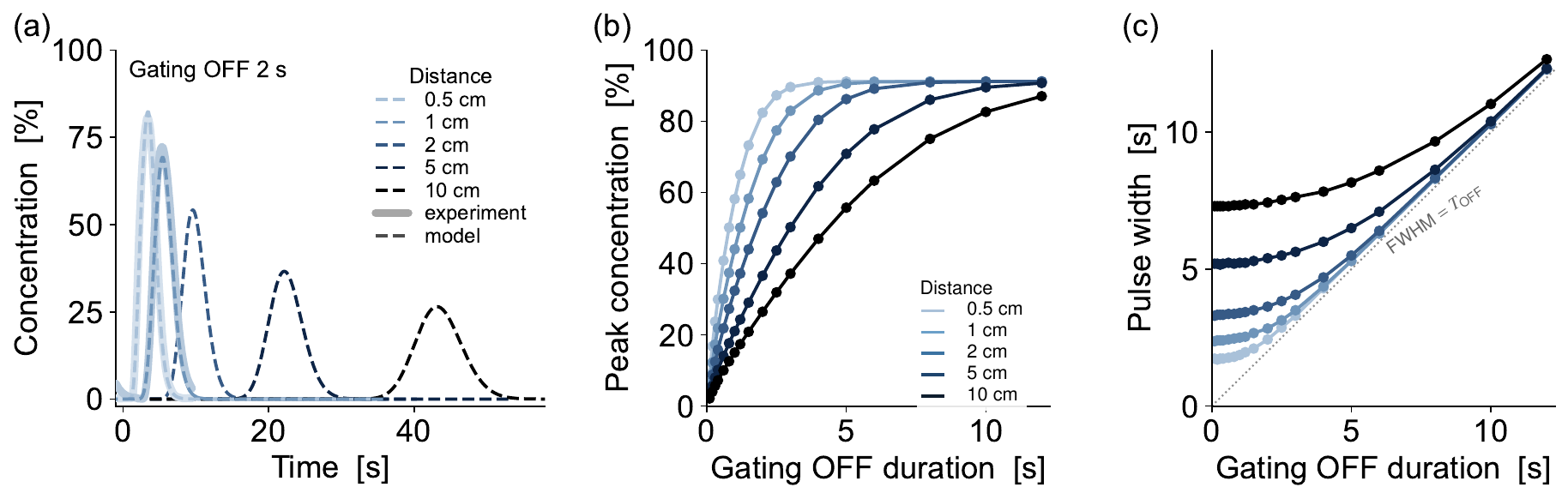}
    \caption{Predicted isolated-pulse evolution across propagation distances $x_s \in \{0.5, 1, 2, 5, 10\}\,\si{cm}$ ($\alpha = 0.841$, static gate plateau $c_{\mathrm{ss}} = 91.2\%$). (a) Concentration profiles for $T_{\mathrm{OFF}} = \SI{2.0}{s}$ referenced to gate opening at the mixer outlet (dashed curves), overlaid with experimental ensemble-mean waveforms at $0.5$ and \SI{1.0}{cm} (thick shaded curves). (b) Peak concentration and (c) pulse full width at half maximum (FWHM) as functions of gating OFF duration $T_{\mathrm{OFF}} \in [0.2, 12]\,\si{s}$. The dotted line in (c) marks $\mathrm{FWHM} = T_{\mathrm{OFF}}$, whereas at short $T_{\mathrm{OFF}}$ downstream FWHM approaches a gate-and-channel floor that converges toward the pure Gaussian impulse-response value $2.35\,\sigma(x_s)$ with increasing distance ($3.0\,\sigma$ at \SI{0.5}{cm}, $2.6\,\sigma$ at \SI{1.0}{cm}, and $2.4\,\sigma$ at \SI{10}{cm}).}
    \label{fig:s1}
\end{figure}

\begin{figure}[!ht]
    \centering
    \includegraphics[width=0.58\textwidth]{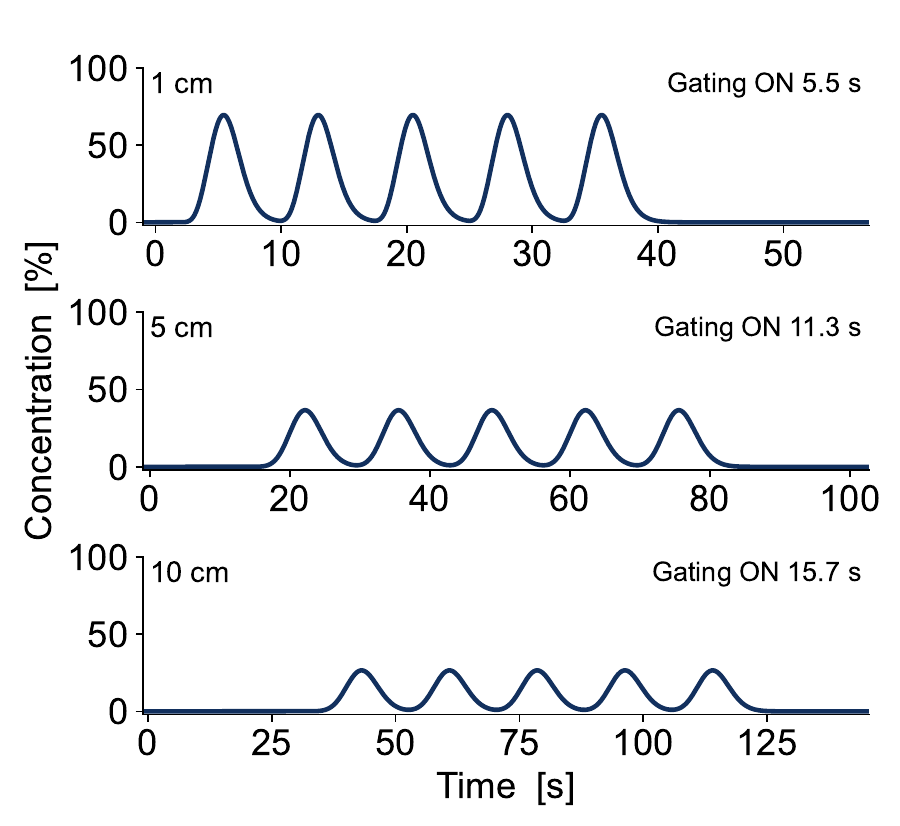}
    \caption{Predicted five-pulse trains ($T_{\mathrm{OFF}} = \SI{2.0}{s}$, $\alpha = 0.841$) operated at the minimum baseline-clearance gating ON interval $T_{\mathrm{ON,min}}$ for which the inter-pulse trough concentration drops below $1\%$ of full scale, namely $T_{\mathrm{ON,min}} = \SI{5.5}{s}$ at \SI{1}{cm} (top), \SI{11.3}{s} at \SI{5}{cm} (middle), and \SI{15.7}{s} at \SI{10}{cm} (bottom), corresponding to the linear scaling relation $T_{\mathrm{ON,min}} \approx 4.69\,\sigma(x_s) + \SI{1.35}{s}$ in Fig.~\ref{fig:design}b of the main text.}
    \label{fig:s2}
\end{figure}

\begin{figure}[!ht]
    \centering
    \includegraphics[width=0.95\textwidth]{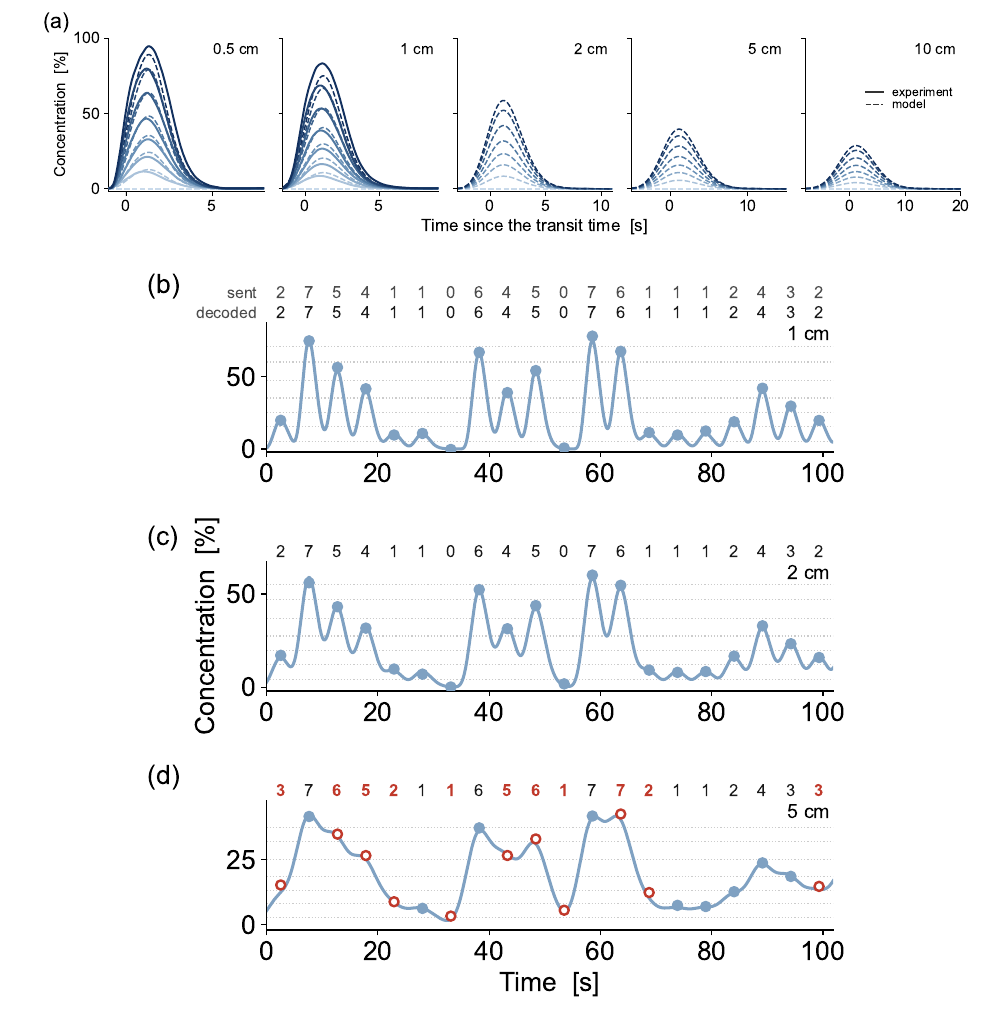}
    \caption{Multi-level 8-CSK signal evolution across $x_s \in [0.5, 10]\,\si{cm}$ ($T_{\mathrm{OFF}} = \SI{2.0}{s}$). (a) Isolated-pulse dictionaries for Symbols~0 to 7 (dashed curves) overlaid with experimental repeatability means at $0.5$ and \SI{1.0}{cm} (solid curves), showing dispersive compression of the dynamic range from $89\%$ at \SI{0.5}{cm} to $29\%$ at \SI{10}{cm}. Panels (b) to (d) show noise-free predicted received waveforms for the 20-symbol illustrative sequence of Fig.~\ref{fig:comm} at $T_{\mathrm{ON}} = \SI{3.0}{s}$ across (b) \SI{1}{cm} ($0/20$ errors), (c) \SI{2}{cm} ($0/20$ errors despite partial pulse overlap), and (d) \SI{5}{cm} ($11/20$ errors, red open circles, caused by severe inter-symbol interference). Horizontal dotted lines mark isolated-pulse midpoint decision thresholds at each distance.}
    \label{fig:s3}
\end{figure}

Figures~\ref{fig:s1} to \ref{fig:s3} present the time-domain concentration waveforms and parameter sweeps up to $x_s = \SI{10}{cm}$ underlying the long-channel design rules discussed in Section~\ref{sec:design} and Fig.~\ref{fig:design} of the main text ($Q_m = \SI{5.0}{\micro\liter\per\minute}$, $u = \SI{2.38}{\milli\meter\per\second}$, $\tau_{\mathrm{open}} = \SI{0.303}{s}$, $\tau_{\mathrm{close}} = \SI{0.594}{s}$, $D_{\mathrm{eff}} = \SI{2.08e-10}{\meter\squared\per\second}$).

\clearpage
\section{Pulse-by-Pulse Switching-Jitter Noise Decomposition}
\label{sec:esi_noise}

Table~\ref{tab:s1} reports the pulse-by-pulse regression statistics relating realised outlet FWHM duration fluctuations ($\sigma_T$) to downstream peak-concentration fluctuations ($\sigma_{\mathrm{peak}}$) across both pulse-width datasets ($\alpha = 0.841$ and $T_{\mathrm{OFF}} \ge \SI{0.5}{s}$, above the outlet switching-width floor). For every recording with $T_{\mathrm{OFF}} \in [0.5, 2.0]\,\si{s}$, where pulses lie along the unsaturated rising flank of the downstream peak curve (Fig.~\ref{fig:pulsewidth}b of the main text), the Pearson correlation between individual outlet pulse duration and downstream peak amplitude reaches $r = 0.87$ to $0.99$, and the empirical linear slope ($\text{pp}\,\text{s}^{-1}$) tracks the local derivative $\partial c_{\mathrm{peak}}/\partial T_{\mathrm{OFF}}$ predicted independently by the three-parameter transport model within $-26\%$ to $+43\%$. At $T_{\mathrm{OFF}} = \SI{3.0}{s}$, duration sensitivity already vanishes at \SI{0.5}{cm} ($r = 0.15$) while remaining active at \SI{1.0}{cm} ($r = 0.93$), and once $T_{\mathrm{OFF}} \ge \SI{4.0}{s}$, pulses form flat plateaus across both stations ($\partial c_{\mathrm{peak}}/\partial T_{\mathrm{OFF}} \to 0$) so that downstream peak SD drops to the intrinsic optical/fluidic baseline ($\le 0.60$~pp).

\begin{table}[H]
    \centering
    \caption{Pulse-by-pulse linear regression of downstream peak concentration against realised outlet pulse duration across the Set~1 ($N = 11$ pulses) and Set~2 ($N = 41$ pulses) pulse-width recordings ($\alpha = 0.841$, $T_{\mathrm{OFF}} \ge \SI{0.5}{s}$), compared with the parameter-free transport-model sensitivity $\partial c_{\mathrm{peak}}/\partial T_{\mathrm{OFF}}$ and predicted peak standard deviation $\sigma_T |\partial c_{\mathrm{peak}}/\partial T_{\mathrm{OFF}}|$ (where Pred.\ SD uses each recording's measured $\sigma_T$ column, whereas the smooth curves in Fig.~\ref{fig:noise}b of the main text use the repeatability mean $\sigma_T = \SI{0.106}{s}$).}
    \label{tab:s1}
    \footnotesize
    \renewcommand{\arraystretch}{0.88}
    \setlength{\tabcolsep}{3.6pt}
    \begin{tabular}{lccc ccccc ccccc}
        \toprule
        & & & & \multicolumn{5}{c}{$x_s = \SI{0.5}{cm}$} & \multicolumn{5}{c}{$x_s = \SI{1.0}{cm}$} \\
        \cmidrule(lr){5-9}\cmidrule(lr){10-14}
        Set & $T_{\mathrm{OFF}}$ & $N$ & $\sigma_T$ & $\sigma_{\mathrm{peak}}$ & $r$ & Slope & Model & Pred.\ SD & $\sigma_{\mathrm{peak}}$ & $r$ & Slope & Model & Pred.\ SD \\
        & {[s]} & & {[s]} & {[pp]} & & {[pp\,s$^{-1}$]} & {[pp\,s$^{-1}$]} & {[pp]} & {[pp]} & & {[pp\,s$^{-1}$]} & {[pp\,s$^{-1}$]} & {[pp]} \\
        \midrule
        Set~1 & 0.6 & 11 & 0.104 & 6.67 & 0.98 & 62.7 & 49.5 & 5.14 & 5.44 & 0.97 & 50.9 & 38.2 & 3.97 \\
 & 0.8 & 11 & 0.116 & 5.46 & 0.96 & 44.9 & 42.6 & 4.96 & 4.82 & 0.96 & 39.7 & 34.4 & 4.01 \\
 & 1 & 11 & 0.070 & 2.67 & 0.96 & 37.0 & 36.7 & 2.55 & 2.29 & 0.97 & 32.0 & 31.4 & 2.19 \\
 & 1.2 & 11 & 0.078 & 3.64 & 0.95 & 44.1 & 30.9 & 2.42 & 2.93 & 0.96 & 35.9 & 28.8 & 2.26 \\
 & 1.6 & 11 & 0.114 & 2.15 & 0.99 & 18.6 & 21.1 & 2.40 & 2.70 & 0.98 & 23.1 & 23.8 & 2.71 \\
 & 2 & 11 & 0.101 & 1.45 & 0.92 & 13.3 & 13.2 & 1.32 & 1.47 & 0.95 & 13.9 & 18.8 & 1.89 \\
 & 3 & 11 & 0.127 & 0.58 & 0.15 & 0.7 & 2.9 & 0.37 & 0.93 & 0.93 & 6.8 & 8.8 & 1.11 \\
 & 4 & 11 & 0.093 & 0.60 & 0.42 & 2.7 & 0.4 & 0.04 & 0.37 & 0.47 & 1.9 & 3.2 & 0.30 \\
 & 5 & 11 & 0.082 & 0.30 & $-0.48$ & $-1.8$ & 0.0 & 0.00 & 0.24 & 0.09 & 0.3 & 0.9 & 0.07 \\
 & 6 & 11 & 0.072 & 0.30 & $-0.45$ & $-1.9$ & 0.0 & 0.00 & 0.14 & 0.58 & 1.1 & 0.2 & 0.02 \\
\midrule
Set~2 & 0.5 & 41 & 0.060 & 4.40 & 0.87 & 64.4 & 53.6 & 3.20 & 3.48 & 0.88 & 51.0 & 40.6 & 2.42 \\
 & 0.75 & 41 & 0.090 & 4.53 & 0.93 & 46.7 & 44.8 & 4.05 & 3.90 & 0.93 & 40.2 & 35.5 & 3.21 \\
 & 1 & 41 & 0.083 & 3.67 & 0.96 & 42.3 & 36.7 & 3.04 & 3.20 & 0.96 & 37.1 & 31.4 & 2.61 \\
 & 1.5 & 41 & 0.106 & 2.14 & 0.96 & 19.4 & 23.4 & 2.48 & 2.53 & 0.96 & 23.0 & 25.0 & 2.64 \\
 & 2 & 41 & 0.116 & 1.77 & 0.93 & 14.2 & 13.2 & 1.52 & 1.98 & 0.96 & 16.5 & 18.8 & 2.18 \\
\bottomrule

    \end{tabular}
\end{table}

\vspace{-6pt}
\section{Model-Predicted vs.\ Pilot-Trained Decision-Feedback Equalisation}
\label{sec:esi_dfe}

Table~\ref{tab:s2} compares the training-free transport-model single-tap decision-feedback equaliser (DFE, Section~\ref{sec:dfe} and Fig.~\ref{fig:dfe} of the main text) against an empirical pilot-trained single-tap DFE on the 500-symbol 8-CSK transmission at $T_{\mathrm{ON}} = \SI{1.0}{s}$ ($T_s = \SI{3.07}{s}$, $0.98~\text{bit~s}^{-1}$). In the training-free model DFE, the feedback tap $c_1(x_s)$ is obtained purely from the isolated-pulse-calibrated forward model by regressing the model-predicted window-maximum shift $y_k^{\mathrm{mod}} - L_{s_k}^{\mathrm{mod}}$ onto $L_{s_{k-1}}^{\mathrm{mod}}$ on a simulated random sequence ($c_1 = 0.000$, $0.029$, and $0.103$ at the outlet, \SI{0.5}{cm}, and \SI{1.0}{cm}) and applied directly to all $N = 500$ symbols without pilot overhead. For comparison, in the empirical pilot-trained benchmark, $c_1$ is estimated by ordinary least squares on the first $100$ received symbols ($c_{\mathrm{pilot}} = 0.000$, $0.020$, and $0.082$) and evaluated out-of-sample on the remaining $400$ symbols. Subtracting the forward-model ISI prediction lowers the residual RMS shift at \SI{1.0}{cm} from $5.3$~pp to $1.8$~pp, and the single-tap model DFE achieves an $8.8\times$ reduction in symbol errors across the full sequence (from $123$ to $14$ over $N = 500$), while also outperforming the empirical pilot tap head-to-head on the identical 400-symbol test block ($13$ versus $19$ errors at \SI{1.0}{cm} and $5$ versus $6$ errors at \SI{0.5}{cm}) without requiring training transmissions.

\begin{table}[H]
    \centering
    \caption{Summary of inter-symbol interference (ISI) amplitude shifts ($y_k - L_{s_k}$) and single-tap decision-feedback equalisation (DFE) performance for the 500-symbol 8-CSK transmission at $T_{\mathrm{ON}} = \SI{1.0}{s}$ ($0.98~\text{bit~s}^{-1}$), comparing the training-free transport-model tap (scored on all $N = 500$ symbols as well as on the last $400$ symbols) against an empirical tap fitted on a 100-symbol pilot and tested on the remaining $N = 400$ symbols.}
    \label{tab:s2}
    \footnotesize
    \setlength{\tabcolsep}{3.8pt}
    \begin{tabular}{l cccc cccc ccc}
        \toprule
        & \multicolumn{4}{c}{Measured ISI shift [pp]} & \multicolumn{4}{c}{Training-free model DFE} & \multicolumn{3}{c}{100-symbol pilot DFE ($N=400$)} \\
        \cmidrule(lr){2-5}\cmidrule(lr){6-9}\cmidrule(lr){10-12}
        Station & Mean & RMS & $r$ (model) & Res.\ RMS & $c_1$ (model) & Thr.\ ($500$) & DFE ($500$) & DFE (last $400$) & $c_1$ (pilot) & Thr.\ ($400$) & DFE ($400$) \\
        \midrule
        Outlet & 0.1 & 1.4 & 0.25 & 1.3 & 0.000 & 1 & 1 & 1 & 0.000 & 1 & 1 \\
\SI{0.5}{cm} & 1.4 & 2.6 & 0.67 & 1.7 & 0.029 & 15 & 6 & 5 & 0.020 & 14 & 6 \\
\SI{1.0}{cm} & 3.8 & 5.3 & 0.88 & 1.8 & 0.103 & 123 & 14 & 13 & 0.082 & 98 & 19 \\
\bottomrule

    \end{tabular}
\end{table}

\end{document}